\documentclass[aps,prd,onecolumn,a4paper,10pt,superscriptaddress,nofootinbib,showkeys,floatfix,nolongbibliography]{revtex4-2}
\usepackage[T1]{fontenc}
\usepackage[utf8]{inputenc}
\usepackage{lmodern}
\usepackage{amsmath}
\usepackage{amssymb}
\usepackage{graphicx}
\usepackage{rotating}
\usepackage[hidelinks]{hyperref}
\usepackage[nameinlink]{cleveref}
\graphicspath{{figures/}}
\crefname{equation}{Eq.}{Eqs.}\Crefname{equation}{Equation}{Equations}
\crefname{figure}{Fig.}{Figs.}\Crefname{figure}{Figure}{Figures}
\crefname{table}{Table}{Tables}\Crefname{table}{Table}{Tables}
\crefname{section}{Sec.}{Secs.}\Crefname{section}{Section}{Sections}
\crefname{subsection}{Sec.}{Secs.}\Crefname{subsection}{Section}{Sections}
\crefname{appendix}{Appendix}{Appendices}
\newcommand{\dd}{\mathrm{d}}
\newcommand{\Madm}{M_{\rm ADM}}

\begin{document}

\title{Throat-Breathing Instability of Einstein-Gravity Wormholes with an Einasto-Sourced Minimal Geometric Deformation}

\author{Z. Yousaf}
\email{zeeshan.math@pu.edu.pk}
\affiliation{Institute of Mathematics, University of the Punjab, Quaid-i-Azam Campus, Lahore-54590, Pakistan}
\author{Abeer M. Albalahi}
\email{a.albalahi@uoh.edu.sa}
\affiliation{Department of Mathematics, College of Science, University of Ha'il, Ha'il 2440, Saudi Arabia}
\author{M. Rizwan}
\email[Corresponding author, ]{mrizwan.math@gmail.com}
\affiliation{Department of Mathematics, University of Management and Technology, Johar Town Campus, Lahore-54782, Pakistan}
\author{Amjad E. Hamza}
\email{ae.hamza@uoh.edu.sa}
\affiliation{Department of Mathematics, College of Science, University of Ha'il, Ha'il 2440, Saudi Arabia}
\author{Akbar Ali}
\email{ak.ali@uoh.edu.sa}
\affiliation{Department of Mathematics, College of Science, University of Ha'il, Ha'il 2440, Saudi Arabia}

\begin{abstract}
We study the radial dynamics of static traversable wormholes in General Relativity in which an Einasto density profile is placed in the decoupled sector of a minimal geometric deformation of the Ellis wormhole. The static background is verified from the Einstein tensor and the Einasto parameters that give a traversable throat with nonzero radial inertia are determined. The time-dependent problem is closed by a local anisotropic response law $\delta p_r=c_r^2\delta\rho$, $\delta p_t=c_t^2\delta\rho$ in the rest frame of the fluid. In comoving gauge on the proper radial distance the full linearized Einstein equations reduce to one master wave equation for the perturbation of the areal radius and the remaining equations vanish identically on its solutions. The static separation of the two sectors does not survive in the dynamics, because the field equations fix only the total perturbed source. At the throat the master equation has indicial exponents $0$ and $3$. The weighted space $L^2_W$ of the Sturm--Liouville form admits only the second branch and therefore excludes perturbations that change the throat radius, although these perturbations are regular solutions with finite metric and matter perturbations. An exact throat equation shows that for weak radial response the throat-breathing mode grows as $e^{\kappa t}$ with $\kappa\to e^{\Phi_0}/r_0$ for every symmetric redshift function. This limit holds for any shape function, so the instability is a property of the throat and not a feature inherited from the Ellis seed alone. Chebyshev collocation, shooting and time evolution give $\omega^2r_0^2=-1.0232269$ for the reference configuration and over four benchmark configurations collocation and shooting agree to $4.4\times10^{-8}$ in $\omega^2r_0^2$ while time evolution agrees to within $10^{-4}$ in $\kappa r_0$. Every admissible configuration of a $3\times25\times25$ parameter grid with four closures has exactly one growing mode. The configurations are therefore unstable, while their throat-preserving (odd) sector is stable against the tested radial modes when $c_t^2\ge0$.
\end{abstract}


\maketitle

\section{Introduction}\label{sec:intro}
Traversable wormholes are solutions of the Einstein equations whose throat connects two asymptotically flat regions. Morris and Thorne formulated the conditions under which such a geometry can be crossed by observers \cite{MorrisThorne1988,MTY1988} and the oldest explicit example is the drainhole of Ellis and Bronnikov \cite{Ellis1973,Bronnikov1973}. A static throat requires matter that violates the null energy condition \cite{HochbergVisser1997,Visser1995}. Whether such matter can hold a throat open over time is a separate question and the static field equations cannot answer it.

In recent years many static wormholes have been built from density profiles taken from galactic dark matter halos. The Einasto profile \cite{Einasto1965} describes simulated cold dark matter halos well \cite{Navarro2004,Merritt2006} and has an analytic mass function \cite{Retana2012}. Wormholes supported by such profiles have been constructed in General Relativity and in modified gravity \cite{EinastoWH2023,EinastoFRT2024,Yousaf2025profiles,Yousaf2026PDU}. A second line of work uses gravitational decoupling by the minimal geometric deformation (MGD) \cite{Ovalle2008,Casadio2015,Ovalle2017,Ovalle2018}. In this method a known seed solution is deformed by an additional source and the field equations split into a seed sector and a decoupled sector. MGD wormholes were obtained by Tello-Ortiz, Maurya and Bargue\~no \cite{TelloOrtiz2021} and later in several other settings \cite{Panyasiripan2024,Alshammari2026PDU}. In Ref.~\cite{Almatroud2025} the Einasto profile was assigned to the decoupled sector of a Morris--Thorne seed with vanishing redshift.

The stability of these models is almost always judged from static quantities. The usual diagnostics are energy conditions, sound speeds derived from the background, the cracking criterion and the equilibrium of forces \cite{Almatroud2025,Yousaf2025profiles}. A second common route is the thin-shell construction of Poisson and Visser \cite{PoissonVisser1995}, which tests a junction surface and not the bulk matter \cite{Yousaf2026thinshell}. Neither route solves the time-dependent field equations of the bulk.

For wormholes supported by a phantom scalar field the bulk problem has been solved. Gonz\'alez, Guzm\'an and Sarbach showed that these solutions have exactly one unstable radial mode \cite{Gonzalez2009a} and followed its nonlinear evolution \cite{Gonzalez2009b}. Shinkai and Hayward found that the Ellis wormhole collapses to a black hole or expands, depending on the sign of the perturbation \cite{ShinkaiHayward2002}. Bronnikov, Konoplya and Zhidenko extended the result to a wider class of phantom scalar solutions \cite{Bronnikov2012} and Cremona, Pizzocchero and Sarbach gave a gauge-invariant formulation \cite{Cremona2020}. The throat of a wormhole is a delicate place for perturbation theory. In the gauge in which the areal radius is the coordinate the perturbation of the throat radius is forced to vanish \cite{Cremona2020} and the effective potential of radial perturbations has a pole there \cite{BronnikovKorolyov2017}. Stable wormholes are known only in special cases. They include a fluid wormhole supported by a radial electric or magnetic field \cite{Bronnikov2013}, wormholes in dilatonic Einstein--Gauss--Bonnet gravity \cite{Kanti2012}, wormholes beyond Horndeski theory \cite{Franciolini2019} and rotating wormholes \cite{Dzhunushaliev2013,Azad2024}.

The present paper asks whether an Einasto-sourced MGD wormhole in Einstein gravity is dynamically stable against smooth radial perturbations. Two points make this question nontrivial. First, a density profile does not fix how the matter responds to compression, so the perturbation problem is open until a response law is specified. Second, it is not known whether the separation into two sectors, which is exact for the static solution, holds for the perturbations. We address both points and then solve the resulting spectral problem.

Our contribution is fourfold. First, we determine the Einasto parameters for which the MGD background is a traversable wormhole with nonzero radial inertia everywhere and we show that a barotropic closure consistent with the background does not exist. Second, we derive the complete linear radial perturbation equations in comoving gauge on the proper radial distance and we show that they reduce to one master equation, while the MGD separation does not survive in the dynamics. Third, we derive the indicial exponents at the throat and an exact throat equation valid for every symmetric redshift function, which shows that the throat-breathing mode grows when the radial response is weak. Because this result holds for any shape function, the instability is not a remnant of the Ellis seed but a property of the throat of every member of the family. Fourth, we compute the spectrum with three independent methods and evaluate it over the admissible parameter space. A comparison with the closest studies is given in Appendix~\ref{app:novelty}.

The paper is organized as follows. \Cref{sec:efe} introduces the spacetime geometry and the field equations. \Cref{sec:mgd} constructs the MGD background with the Einasto sector and determines its admissible parameters. \Cref{sec:energy} examines the energy conditions and the curvature. \Cref{sec:closure} specifies the matter response. \Cref{sec:pert} derives the linear perturbation equations and \cref{sec:throat} analyzes the throat, the asymptotic region and the spectral problem. \Cref{sec:numerics} presents the numerical spectrum and its convergence. The last section summarizes our conclusions and their limitations.

\section{Spacetime geometry and Einstein field equations}\label{sec:efe}
We use geometrized units with $G=c=1$ and the signature $(-,+,+,+)$. A prime on a function of $r$ denotes $\dd/\dd r$.

\subsection{Line element and matter content}
We describe a static, spherically symmetric wormhole by the Morris--Thorne line element \cite{MorrisThorne1988}
\begin{equation}\label{eq:metric}
\dd s^2=-e^{2\Phi(r)}\dd t^2+\frac{\dd r^2}{N(r)}+r^2\left(\dd\theta^2+\sin^2\theta\,\dd\phi^2\right),\qquad N(r)=1-\frac{b(r)}{r},
\end{equation}
where $\Phi$ is the redshift function and $b$ is the shape function. The throat is the sphere $r=r_0$ at which $b(r_0)=r_0$. The source is an anisotropic fluid at rest,
\begin{equation}\label{eq:source}
T^{\mu}{}_{\nu}=\operatorname{diag}(-\rho,p_r,p_t,p_t),\qquad \Delta=p_t-p_r ,
\end{equation}
with energy density $\rho$, radial pressure $p_r$, tangential pressure $p_t$ and anisotropy $\Delta$.

\subsection{Curvature and field equations}
The nonvanishing Christoffel symbols of \cref{eq:metric} are
\begin{align}
&\Gamma^{t}{}_{tr}=\Phi',\quad \Gamma^{r}{}_{tt}=Ne^{2\Phi}\Phi',\quad \Gamma^{r}{}_{rr}=-\frac{N'}{2N},\quad \Gamma^{r}{}_{\theta\theta}=-rN,\quad \Gamma^{r}{}_{\phi\phi}=-rN\sin^2\theta,\nonumber\\
&\Gamma^{\theta}{}_{r\theta}=\Gamma^{\phi}{}_{r\phi}=\frac1r,\quad \Gamma^{\theta}{}_{\phi\phi}=-\sin\theta\cos\theta,\quad \Gamma^{\phi}{}_{\theta\phi}=\cot\theta .\label{eq:christoffel}
\end{align}
The Riemann tensor is diagonal on index pairs. Its independent components, without summation, are
\begin{align}
K_{tr}&\equiv R^{tr}{}_{tr}=-N\left(\Phi''+\Phi'^2\right)-\frac{N'\Phi'}{2}, & K_{t\theta}&\equiv R^{t\theta}{}_{t\theta}=-\frac{N\Phi'}{r},\label{eq:K1}\\
K_{r\theta}&\equiv R^{r\theta}{}_{r\theta}=-\frac{N'}{2r}, & K_{\theta\phi}&\equiv R^{\theta\phi}{}_{\theta\phi}=\frac{1-N}{r^2}.\label{eq:K2}
\end{align}
The Einstein tensor is minus the sum of the components on the planes orthogonal to the chosen direction and $G^{\mu}{}_{\nu}=8\pi T^{\mu}{}_{\nu}$ gives
\begin{align}
8\pi\rho&=\frac{b'}{r^2},\label{eq:rho}\\
8\pi p_r&=-\frac{b}{r^3}+\frac{2N\Phi'}{r},\label{eq:pr}\\
8\pi p_t&=N\left(\Phi''+\Phi'^2+\frac{\Phi'}{r}\right)+\frac{N'}{2}\left(\Phi'+\frac1r\right).\label{eq:pt}
\end{align}
We derived \cref{eq:pt} directly from the angular component and checked that it coincides with the form given by Morris and Thorne \cite{MorrisThorne1988}.

\subsection{Conservation equation}
The radial component of $\nabla_\mu T^{\mu}{}_{r}=0$ reads
\begin{equation}\label{eq:tov}
p_r'+\Phi'(\rho+p_r)+\frac{2}{r}(p_r-p_t)=0 .
\end{equation}
It holds identically on \cref{eq:rho,eq:pr,eq:pt}. At the throat \cref{eq:pr} gives $8\pi p_r(r_0)=-1/r_0^2$ for every finite $\Phi$. The radial stress at the throat is therefore a tension fixed by the throat radius alone. This fact governs the dynamics found below.

\section{Minimal geometric deformation and the Einasto sector}\label{sec:mgd}

\subsection{Decomposition of the source}
In the MGD approach \cite{Ovalle2017,Ovalle2018} the source is written as
\begin{equation}\label{eq:split}
T_{\mu\nu}=T^{(s)}_{\mu\nu}+\alpha\,\theta_{\mu\nu},
\end{equation}
where $T^{(s)}_{\mu\nu}$ supports a seed geometry and $\theta_{\mu\nu}$ is an additional source with coupling $\alpha$. Only the radial metric function is deformed, $N=N_s+\alpha f(r)$, so that $b=b_s-\alpha rf$ while $\Phi$ is shared. Since \cref{eq:rho,eq:pr,eq:pt} are linear in $N$ at fixed $\Phi$, the split is exact and the decoupled sector reads
\begin{align}
8\pi\rho^{\theta}&=-\frac{\alpha(rf)'}{r^2},\qquad 8\pi p_r^{\theta}=\frac{\alpha f(1+2r\Phi')}{r^2},\nonumber\\
8\pi p_t^{\theta}&=\alpha f\left(\Phi''+\Phi'^2+\frac{\Phi'}{r}\right)+\frac{\alpha f'}{2}\left(\Phi'+\frac1r\right).\label{eq:theta}
\end{align}

For every $\Phi$, $b_s$ and $f$ the seed sector and the decoupled sector each satisfy \cref{eq:tov} separately. Each sector is the Einstein tensor of a metric of the form \eqref{eq:metric} with the same $\Phi$, minus a multiple of another such tensor. Each therefore obeys the contracted Bianchi identity, which for a static source is \cref{eq:tov}.

\subsection{Seed and Einasto assignment}
We take the Ellis seed $b_s=r_0^2/r$ with $\Phi=0$ \cite{Ellis1973,Bronnikov1973}, whose source is
\begin{equation}\label{eq:seed}
\rho^{(s)}=p_r^{(s)}=-\frac{r_0^2}{8\pi r^4},\qquad p_t^{(s)}=\frac{r_0^2}{8\pi r^4}.
\end{equation}
The Einasto density
\begin{equation}\label{eq:einasto}
\rho_E(r)=\rho_s\exp\left\{-\frac{2}{\alpha_E}\left[\left(\frac{r}{r_s}\right)^{\alpha_E}-1\right]\right\}
\end{equation}
is assigned to the decoupled sector, $\alpha\rho^\theta=\rho_E$. Here $\rho_s$ is the density at the scale radius $r_s$ and $\alpha_E$ is the shape index \cite{Einasto1965,Navarro2004}. Requiring the throat to stay at $r_0$ fixes the decoupling function as $\alpha rf=-2M_E$ with
\begin{equation}\label{eq:ME}
M_E(r)=4\pi\int_{r_0}^{r}\rho_E\tilde r^2\dd\tilde r=\frac{4\pi\rho_se^{2/\alpha_E}r_s^3}{\alpha_E}\left(\frac{\alpha_E}{2}\right)^{3/\alpha_E}\Gamma\!\left(\frac{3}{\alpha_E}\right)\Big[P\big(\tfrac{3}{\alpha_E},X(r)\big)-P\big(\tfrac{3}{\alpha_E},X(r_0)\big)\Big],
\end{equation}
where $X=(2/\alpha_E)(r/r_s)^{\alpha_E}$ and $P$ is the regularized lower incomplete gamma function \cite{Retana2012}. The shape function and the decoupled source then read
\begin{equation}\label{eq:model}
b(r)=\frac{r_0^2}{r}+2M_E(r),\qquad \rho^\theta=\rho_E,\qquad p_r^\theta=-\frac{M_E}{4\pi r^3},\qquad p_t^\theta=\frac{M_E}{8\pi r^3}-\frac{\rho_E}{2}.
\end{equation}
We write $\rho^\theta$ for $\alpha\rho^\theta$ from here on. The Einasto sector thus carries a radial tension and the exotic density is carried by the seed. The same assignment of the Einasto profile to the decoupled sector was used with a Morris--Thorne seed in Ref.~\cite{Almatroud2025}. The seed itself can be read as phantom dust with density $-2r_0^2/(8\pi r^4)$ plus a radial magnetic field of charge $r_0$, since the two stress tensors add up to \cref{eq:seed}. This reading underlies the stable example of Ref.~\cite{Bronnikov2013} and we return to it in \cref{sec:conclusions}.

\subsection{Throat, flaring out and admissible parameters}
The geometry \eqref{eq:metric} with $\Phi=0$ and the shape function \eqref{eq:model} is a traversable wormhole whose perturbation problem has nonzero radial inertia everywhere if and only if
\begin{align}
&\rho_E(r_0)<\frac{1}{4\pi r_0^2},\label{eq:flare}\\
&N(r)>0\quad\text{for}\ r>r_0,\label{eq:Npos}\\
&4\pi r^4\rho_E(r)<r_0^2+rM_E(r)\quad\text{for}\ r\ge r_0 .\label{eq:inertia}
\end{align}
The throat condition $b(r_0)=r_0$ holds because $M_E(r_0)=0$. The derivative $b'(r_0)=-1+8\pi r_0^2\rho_E(r_0)$ is below one exactly when \cref{eq:flare} holds, which is the flaring-out condition \cite{MorrisThorne1988}. \Cref{eq:Npos} excludes a second throat or a horizon. From \cref{eq:rho,eq:pr} one has $8\pi(\rho+p_r)=(b'r-b)/r^3=-N'/r$ with $r^2N'=2r_0^2/r+2M_E-8\pi r^3\rho_E$. The inertial density $\rho+p_r$ multiplies $\delta\Phi'$ in the perturbed Euler equation of \cref{sec:pert} and it is nonzero everywhere exactly when \cref{eq:inertia} holds. A zero of $\rho+p_r$ is a singular point of the master equation, at which the problem is not well posed in the form studied here.

The three conditions are independent restrictions. We call a configuration admissible when all three hold. Outside this set the background either fails to flare out, closes again, or has a radius at which the radial inertia vanishes.

\subsection{Global quantities}
The ADM mass is $\Madm=\lim_{r\to\infty}b/2=M_E(\infty)$, which is finite because $\rho_E$ decays faster than any power. The Komar mass is proportional to $r^2e^{\Phi}\Phi'\sqrt N$ and vanishes for $\Phi=0$. A test particle at rest therefore feels no Newtonian attraction although $\Madm>0$. Asymptotic flatness and finite ADM mass hold, yet the source has power-law tails, $8\pi\rho\simeq-r_0^2/r^4$ and $8\pi p_r\simeq-2\Madm/r^3$. The vanishing of $\Phi$ is consistent with all three field equations, so it is a choice of model and not an approximation. The throat equation of \cref{sec:throat} holds for any symmetric $\Phi$.

\subsection{Benchmark configurations}
We present results for the four configurations of \cref{tab:bench}, labelled B1 to B4. They cover the shape index from $0.17$, typical of cold dark matter halos \cite{Navarro2004}, to $1$. All four are admissible and they are inputs, not fits to data. Units are $r_0=1$.

\begin{table}[t]
\caption{Benchmark configurations. The columns give the Einasto parameters, the ADM mass, the flaring-out derivative, the Einasto density at the throat, the minimum over $r\ge r_0$ of $r^3N'$, which is positive when \cref{eq:inertia} holds and the throat value of the Kretschmann scalar.}\label{tab:bench}
\begin{ruledtabular}
\begin{tabular}{lccccccc}
Configuration & $\rho_sr_0^2$ & $r_s/r_0$ & $\alpha_E$ & $\Madm/r_0$ & $b'(r_0)$ & $\min r^3N'$ & $\mathcal K(r_0)\,r_0^4$\\
\hline\rule{0pt}{2.6ex}%
B1 & $1\times10^{-3}$ & $2.0$ & $0.17$ & $1.2329$ & $-0.9071$ & $1.693$ & $11.27$\\
B2 & $5\times10^{-3}$ & $1.5$ & $0.50$ & $0.6017$ & $-0.7382$ & $1.462$ & $10.04$\\
B3 & $1\times10^{-3}$ & $3.0$ & $1.00$ & $0.6078$ & $-0.9047$ & $0.975$ & $11.26$\\
B4 & $1\times10^{-2}$ & $1.0$ & $0.30$ & $0.5941$ & $-0.7487$ & $1.613$ & $10.12$\\
\end{tabular}
\end{ruledtabular}
\end{table}

\begin{figure}[t]
\centering
\includegraphics[width=0.92\textwidth]{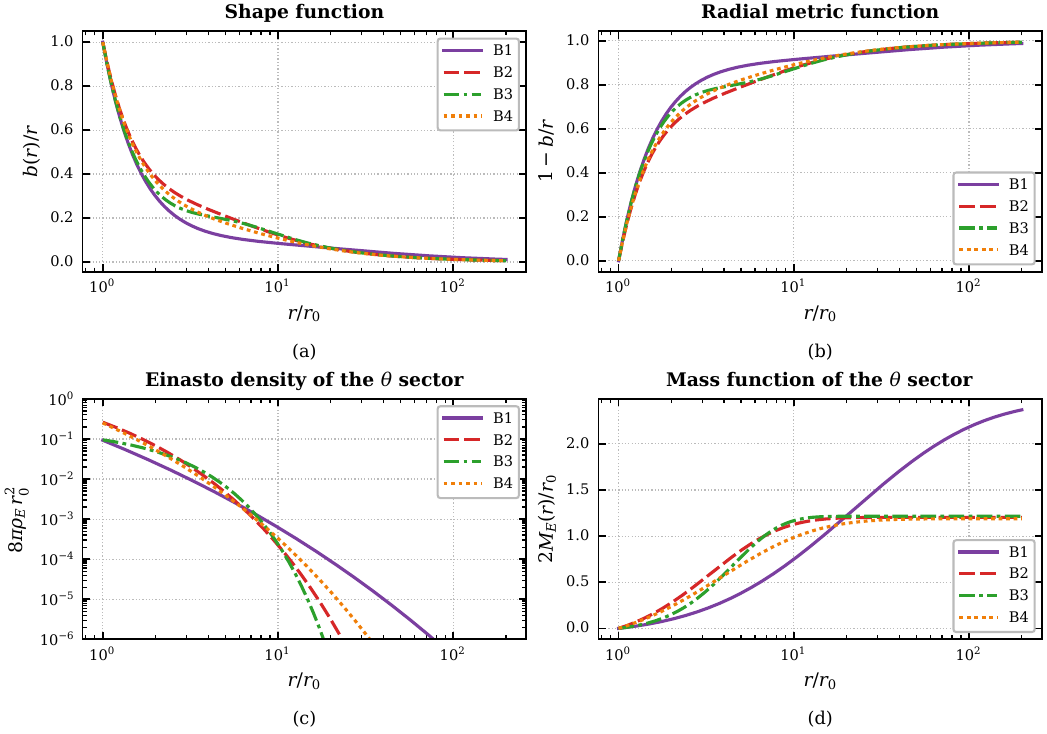}
\caption{Background of the four configurations of \cref{tab:bench}. The panels show (a) $b/r$, (b) the radial metric function $1-b/r$, (c) the Einasto density of the decoupled sector, shown down to $10^{-6}$ and (d) its mass function $2M_E$.}\label{fig:background}
\end{figure}

\Cref{fig:background} shows the background. The ratio $b/r$ equals one at the throat and decreases outward. The radial metric function vanishes at the throat, rises and approaches one at large radius. The Einasto density decays slowest for B1, whose shape index is smallest and falls below $10^{-6}r_0^{-2}$ in units of $8\pi\rho_E$ at $r\simeq77r_0$ for B1 and between $18r_0$ and $33r_0$ for the other three. Its mass function approaches $2\Madm$, which is $2.47r_0$ for B1 and between $1.19r_0$ and $1.22r_0$ for the others.

\section{Energy conditions and curvature}\label{sec:energy}
Energy conditions restrict the matter and for a wormhole they must fail at the throat. We state them for the anisotropic fluid and evaluate them for the model.

\subsection{Null and weak energy conditions}
The null energy condition demands $\rho+p_r\ge0$ and $\rho+p_t\ge0$. The weak energy condition adds $\rho\ge0$.

\subsection{Dominant and strong energy conditions}
The dominant energy condition requires $\rho\ge|p_r|$ and $\rho\ge|p_t|$. The strong energy condition requires $\rho+p_r\ge0$, $\rho+p_t\ge0$ and $\rho+p_r+2p_t\ge0$.

\subsection{Evaluation for the model}
For every admissible configuration with $\Phi=0$ one has
\begin{equation}\label{eq:ec}
\rho+p_r<0,\qquad \rho+p_t=\frac{\rho_E}{2}+\frac{M_E}{8\pi r^3}>0,\qquad \rho+p_r+2p_t=0 .
\end{equation}
The radial null energy condition is violated everywhere, the tangential one holds everywhere and the active gravitational mass density vanishes identically. At the throat $8\pi(\rho+p_r)=-2r''(0)/r_0$, where $r(l)$ is the areal radius as a function of the proper radial distance. The first relation in \cref{eq:ec} is \cref{eq:inertia}. The second follows from \cref{eq:seed,eq:model}. For $\Phi=0$, \cref{eq:pt} gives $8\pi p_t=N'/(2r)$ and \cref{eq:rho,eq:pr} then give $8\pi(\rho+p_r+2p_t)=0$. The throat value follows from $r'(l)^2=N$, which gives $r''=N'/2$.

\Cref{eq:ec} is a statement about the static source only. It does not decide whether the configuration is stable, as the following sections show. The density is negative at the throat, so the weak and dominant conditions also fail there.

\begin{figure}[t]
\centering
\includegraphics[width=0.92\textwidth]{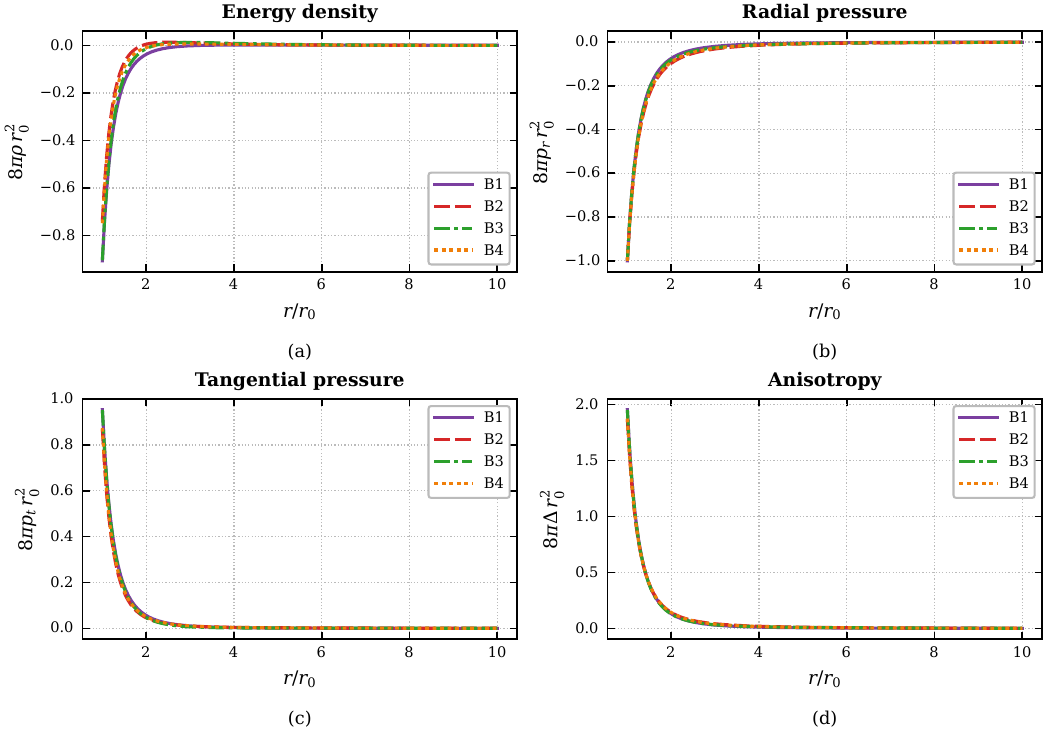}
\caption{Variation of (a) the energy density, (b) the radial pressure, (c) the tangential pressure and (d) the anisotropy for the four configurations of \cref{tab:bench}.}\label{fig:matter}
\end{figure}

\begin{figure}[t]
\centering
\includegraphics[width=0.92\textwidth]{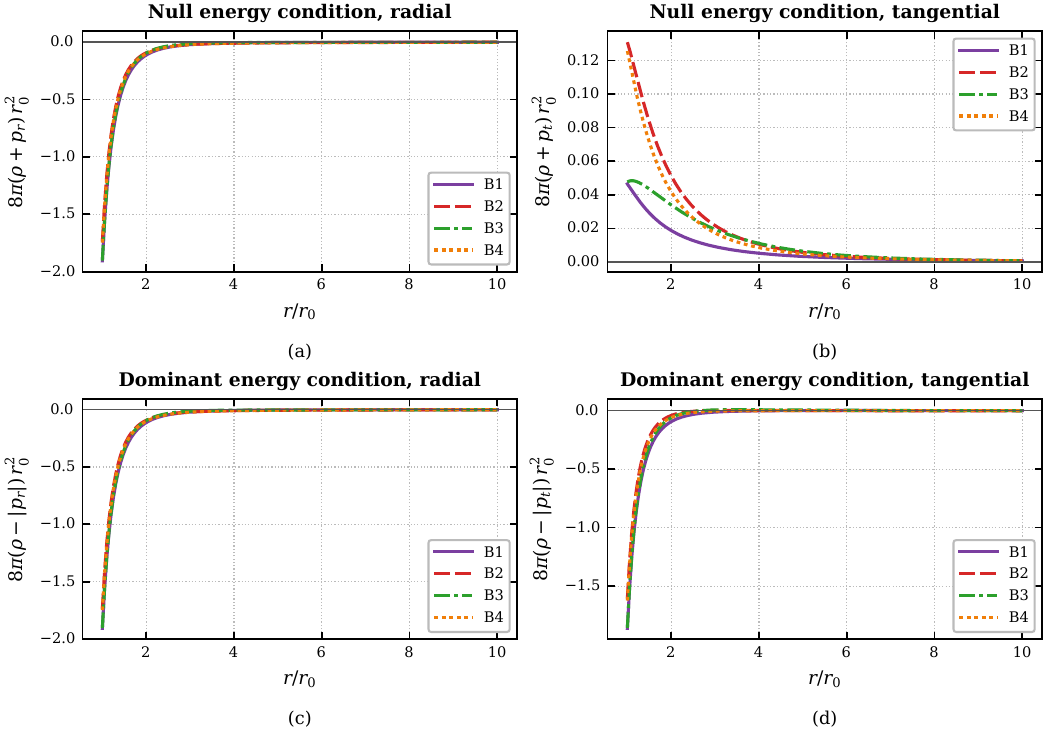}
\caption{Energy condition functions for the four configurations of \cref{tab:bench}. The panels show (a) $\rho+p_r$, (b) $\rho+p_t$, (c) $\rho-|p_r|$ and (d) $\rho-|p_t|$. The horizontal line marks zero.}\label{fig:energy}
\end{figure}

\Cref{fig:matter} presents the matter variables. The energy density is negative at the throat, where $8\pi\rho r_0^2=-1+8\pi r_0^2\rho_E(r_0)$ and approaches zero from below at large radius. The radial pressure equals $-1/(8\pi r_0^2)$ at the throat for every configuration and stays negative. The tangential pressure and the anisotropy are positive. \Cref{fig:energy} shows that $\rho+p_r$ is negative throughout, in agreement with \cref{eq:ec}, while $\rho+p_t$ is positive. The dominant condition fails near the throat for all four configurations.

\subsection{Curvature scalars}
\begin{figure}[t]
\centering
\includegraphics[width=0.92\textwidth]{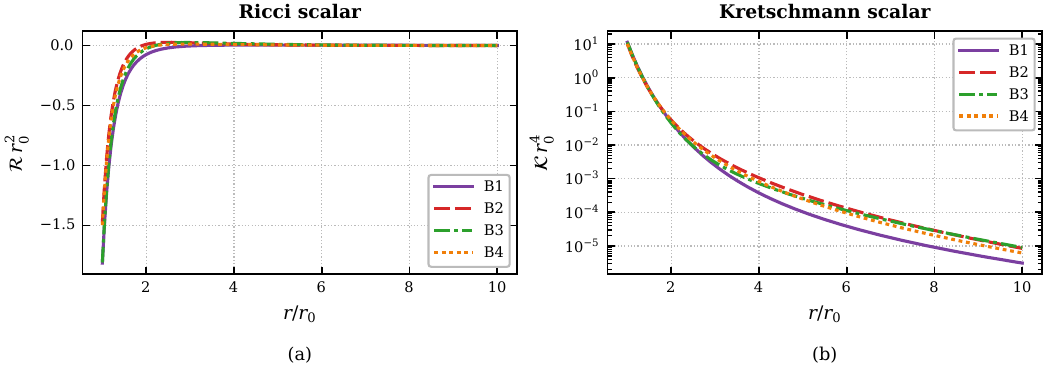}
\caption{(a) Ricci scalar and (b) Kretschmann scalar for the four configurations of \cref{tab:bench}.}\label{fig:curv}
\end{figure}

For $\Phi=0$ the Ricci and Kretschmann scalars are
\begin{equation}\label{eq:curv}
\mathcal R=\frac{2b'}{r^2},\qquad \mathcal K=\frac{2\left(r^2b'^2-2rbb'+3b^2\right)}{r^6},\qquad \mathcal K(r_0)=\frac{2\left[b'(r_0)^2-2b'(r_0)+3\right]}{r_0^4}.
\end{equation}
Both are finite for $r\ge r_0$, as \cref{fig:curv} shows. The Ricci scalar is negative at the throat and the Kretschmann scalar is largest there, with the values listed in \cref{tab:bench}.

\section{Matter response}\label{sec:closure}
A static solution specifies the density and the pressures, but not how they change when the matter is compressed.

\subsection{Why the density profile is not enough}
The perturbed configuration has six unknown functions, namely $\delta R$, $\delta\Lambda$ and $\delta\Phi$ in the metric and $\delta\rho$, $\delta p_r$ and $\delta p_t$ in the source. The Einstein equations give four relations, one combination of which is the Bianchi identity. Two relations are missing and they must come from the matter. A static profile $\rho(r)$ such as the Einasto law contains no information about them.

\subsection{Anisotropic response law}
We use comoving coordinates, in which the four-velocity of the fluid is $u=e^{-\Phi-\delta\Phi}\partial_t$. Eulerian and Lagrangian perturbations then coincide and we impose the local response law
\begin{equation}\label{eq:closure}
\delta p_r=c_r^2\,\delta\rho,\qquad \delta p_t=c_t^2\,\delta\rho ,
\end{equation}
with constant coefficients $c_r^2$ and $c_t^2$ defined in the rest frame of the fluid. Laws of this type are standard in studies of radial pulsations of anisotropic stars \cite{Horvat2011,HerreraSantos1997}. The master equation derived below has principal part $c_r^2\partial_l^2$, so $c_r^2$ is the square of the radial propagation speed. Hyperbolicity requires $c_r^2>0$ and causality requires $c_r^2\le1$. The coefficient $c_t^2$ enters only lower-order terms. We vary $c_r^2$ from $0.01$ to $1$ and $c_t^2$ from $-1$ to $1$.

No barotropic law $p_r=P(\rho)$ with bounded $\dd P/\dd\rho$ is consistent with the background. A barotropic law through the background would give $c_r^2=p_r'/\rho'$. At large radius $8\pi\rho\simeq-r_0^2/r^4$ and $8\pi p_r\simeq-2\Madm/r^3$, so $p_r'/\rho'\simeq3\Madm r/(2r_0^2)$, which grows without bound.

The law \eqref{eq:closure} is therefore a phenomenological specification of the response and not an equation of state from which the background follows. All growth rates below are conditional on it. The throat relation \eqref{eq:throat} in the limit $c_r^2\to0$ is the one statement that does not depend on the values of the coefficients.

\subsection{The decomposition in the time-dependent problem}
In the time-dependent problem the field equations fix only the total perturbed source $\delta T_{\mu\nu}=\delta T^{(s)}_{\mu\nu}+\alpha\,\delta\theta_{\mu\nu}$. Separate conservation of the two perturbed sectors holds only if a separate response law is specified for each. Both sectors couple to the same perturbed metric. The perturbed Einstein tensor $\delta G_{\mu\nu}$ is a single tensor and the field equations equate it to the total perturbed source. The split of $\delta\rho$, $\delta p_r$ and $\delta p_t$ between the sectors is not determined by these equations. Fixing it requires a second response law and a second fluid velocity, that is a two-fluid model with additional dynamical variables.

The static separation of the two sectors (\cref{sec:mgd}) therefore does not extend automatically to the perturbations. We close the problem with one response law for the total fluid. The Einasto assignment then enters the dynamics only through the background functions $b$, $\rho$, $p_r$ and $p_t$.

\section{Linear radial perturbations}\label{sec:pert}

\subsection{Gauge and perturbed metric}
The areal radius cannot serve as a coordinate at the throat, where $\dd r/\dd l=0$ and the gauge in which it is used forces the perturbation of the throat radius to vanish \cite{Cremona2020}. We therefore label the background by the proper radial distance $l$, with $\dd l=\dd r/\sqrt N$ and $l=0$ at the throat and write the perturbed metric as
\begin{equation}\label{eq:pmetric}
\dd s^2=-e^{2(\Phi+\epsilon\,\delta\Phi)}\dd t^2+e^{2\epsilon\,\delta\Lambda}\dd l^2+\left(r+\epsilon\,\delta R\right)^2\dd\Omega^2,
\end{equation}
where $\delta\Phi$, $\delta\Lambda$ and $\delta R$ depend on $t$ and $l$ and the fluid is comoving. In this subsection a prime denotes $\partial_l$. Two gauge functions have been used to make the fluid comoving and to remove $g_{tl}$. The remaining freedom is a static relabelling $l\to l+\xi(l)$, which cannot produce growth and a shift of $\delta\Phi$ by a function of $t$, which we fix by $\delta\Phi\to0$ at infinity. Because $r'(0)=0$, the throat value $\delta R(t,0)$ is invariant under the static relabelling.

\subsection{Constraints and evolution equations}
We take a harmonic dependence $e^{i\omega t}$. The momentum constraint $\delta G^{l}{}_{t}=0$, which expresses the absence of a heat flux, gives
\begin{equation}\label{eq:mom}
\delta\Lambda=\frac{\delta R'-\Phi'\delta R}{r'} .
\end{equation}
The energy constraint $\delta G^{t}{}_{t}=-8\pi\delta\rho$ then gives
\begin{equation}\label{eq:drho}
\delta\rho=-(\rho+p_r)\,\delta\Lambda-2(\rho+p_t)\frac{\delta R}{r} .
\end{equation}
The radial component of the conservation law gives the perturbed Euler equation
\begin{equation}\label{eq:euler}
(\rho+p_r)\,\delta\Phi'=-\delta p_r'-(\delta\rho+\delta p_r)\Phi'-2(\delta p_r-\delta p_t)\frac{r'}{r}-2(p_r-p_t)\left(\frac{\delta R}{r}\right)' ,
\end{equation}
and the radial field equation $\delta G^{l}{}_{l}=8\pi\delta p_r$ gives the acceleration of the areal radius,
\begin{equation}\label{eq:accel}
\omega^2e^{-2\Phi}\delta R=8\pi p_r\,\delta R+4\pi r\,\delta p_r-\frac{2r'\Phi'}{r}\delta R+\Phi'\delta R'-2\Phi'^2\delta R-r'\,\delta\Phi' .
\end{equation}

\subsection{Master equation}
With the response law \eqref{eq:closure}, the linearized Einstein equations for the metric \eqref{eq:pmetric} are equivalent to \cref{eq:mom,eq:drho,eq:euler} together with the master equation
\begin{equation}\label{eq:master}
c_r^2\,\delta R''+B(l)\,\delta R'+\left[C(l)+\omega^2e^{-2\Phi}\right]\delta R=0 .
\end{equation}
The coefficients $B$ and $C$ are rational functions of $r$, $\Phi$, $c_r^2$, $c_t^2$ and their derivatives, with denominators proportional to $r'(\Phi'r'-r'')$. The angular equation $\delta G^{\theta}{}_{\theta}=8\pi\delta p_t$ is satisfied identically on solutions of \cref{eq:master}.

Eliminating $\delta\Phi'$ between \cref{eq:euler} and the radial field equation and using \cref{eq:mom,eq:drho,eq:closure} gives an equation of second order in $\delta R$, which is \cref{eq:master}. Its coefficient of $\delta R''$ is $c_r^2$ and its coefficient of $\omega^2\delta R$ is $e^{-2\Phi}$. Substituting $\delta\Phi'$, $\delta\Phi''$ and $\delta R'''$ from \cref{eq:euler,eq:master} into the angular equation leaves a residual that reduces to zero. Both reductions were carried out in SymPy and independently in Maxima. The denominator $\Phi'r'-r''$ is proportional to $\rho+p_r$ by \cref{eq:rho,eq:pr} written in $l$.

For $\Phi=0$ and constant coefficients it is convenient to use the areal radius on one side of the throat, $\delta R(t,l)=Y(r)e^{i\omega t}$ with $r'=\sqrt N$ and $r''=N'/2$. \Cref{eq:master} becomes
\begin{equation}\label{eq:areal}
c_r^2\left[NY_{rr}+Q_1Y_r+GY\right]+\omega^2Y=0,
\end{equation}
with
\begin{align}
Q_1&=\frac{4N^2(c_r^2+1)+2NN'r(2c_r^2-2c_t^2-1)+2NN''c_r^2r^2-4N(c_r^2+1)-N'^2c_r^2r^2}{2N'c_r^2r^2},\label{eq:Q1}\\
G&=\frac{-4N^2(c_r^2+2c_t^2+1)+2NN'r(c_r^2-2c_t^2)+2NN''c_r^2r^2+4N(c_r^2+2c_t^2+1)-N'^2c_r^2r^2+2N'r(c_r^2+1)}{2N'c_r^2r^3},\label{eq:G}
\end{align}
where here a prime denotes $\dd/\dd r$. These are the coefficients used in the numerical work of \cref{sec:numerics}.

\section{Throat, asymptotic region and spectral problem}\label{sec:throat}

\subsection{Behaviour at the throat}
Let $r(l)$, $\Phi(l)$, $c_r^2(l)$ and $c_t^2(l)$ be smooth and even in $l$ with $r''(0)=a>0$. Then $lB/c_r^2\to-2$ and $l^2C/c_r^2\to0$ as $l\to0$, so the indicial exponents of \cref{eq:master} at the throat are $0$ and $3$. Inserting the even expansions into $B$ and $C$ and taking the limits gives the stated values, so the indicial equation is $s(s-1)-2s=s(s-3)=0$. The calculation holds for arbitrary even $\Phi$ and arbitrary even response coefficients.

There is no solution linear in $l$, because \cref{eq:mom} with $r'(0)=0$ requires $\delta R'(0)=\Phi'(0)\delta R(0)=0$ for a regular $\delta\Lambda$. Smooth perturbations therefore fall into two classes. Even perturbations are analytic in $l^2$ and may have $\delta R(0)\ne0$, so that the throat radius breathes. Odd perturbations behave as $l^3$ near the throat, leave the throat radius unchanged and move the two sides in opposite directions. The function $|l|^3$ is excluded because it is not smooth.

For a smooth even perturbation the master equation at the throat reduces to the exact relation
\begin{equation}\label{eq:throat}
\omega^2e^{-2\Phi_0}=-\frac{1}{r_0^2}-c_r^2\left[\frac{1-ar_0+2\Phi''(0)r_0^2}{r_0^2}-\frac{\delta R''(0)}{\delta R(0)}\right],
\end{equation}
where $\Phi_0=\Phi(0)$, $a=r''(0)$ and $c_r^2$ is evaluated at the throat. The throat value of $C$ is $C(0)=[1+c_r^2(1-ar_0+2\Phi''(0)r_0^2)]/r_0^2$. For an even solution $\delta R'\simeq\delta R''(0)\,l$, so $B\delta R'\to-2c_r^2\delta R''(0)$ by the limit $lB/c_r^2\to-2$. \Cref{eq:master} at $l=0$ is then $-c_r^2\delta R''(0)+[C(0)+\omega^2e^{-2\Phi_0}]\delta R(0)=0$, which is \cref{eq:throat}.

In particular, as $c_r^2\to0$ at fixed background every smooth even mode with $\delta R(0)\ne0$ satisfies
\begin{equation}\label{eq:weak}
\omega^2e^{-2\Phi_0}\to-\frac{1}{r_0^2},
\end{equation}
whatever the shape function and the symmetric redshift function. The throat then grows or contracts as $e^{\kappa t}$ with $\kappa=e^{\Phi_0}/r_0$.

The physical content is simple. The radial tension $8\pi p_r(r_0)=-1/r_0^2$ is fixed by the throat radius and the only restoring term in \cref{eq:throat} is proportional to the radial response. A positive Einasto density increases $a=(1-b'(r_0))/(2r_0)$ only slightly for admissible parameters, since $b'(r_0)$ stays close to $-1$. A stable throat would require $c_r^2[\delta R''(0)/\delta R(0)-(1-ar_0+2\Phi''(0)r_0^2)/r_0^2]>1/r_0^2$, which the numerical results of \cref{sec:numerics} never realise.

\subsection{Self-adjoint form and function space}
With $P=\exp\int B/c_r^2\,\dd l$ and $W=Pe^{-2\Phi}/c_r^2$, \cref{eq:master} takes the Sturm--Liouville form
\begin{equation}\label{eq:sl}
\left(P\delta R'\right)'+\frac{PC}{c_r^2}\delta R+\omega^2W\delta R=0 .
\end{equation}
Because $lB/c_r^2\to-2$, $P\propto l^{-2}$ near the throat. The norm $\int W|\delta R|^2\dd l$ therefore diverges for every even perturbation with $\delta R(0)\ne0$ and converges for odd perturbations. The factor $l^{-2}$ in $P$ and $W$ comes from the coefficients of \cref{eq:master}, which contain $r'$ in the denominator and $r'$ vanishes at the throat. The $W$-norm is therefore a property of the variable $\delta R$ and not the physical energy of the perturbation. For even modes the perturbations $\delta\Lambda$ and $\delta\rho$ given by \cref{eq:mom,eq:drho} remain finite at the throat. With the tortoise coordinate $x=\int e^{-\Phi}\dd l/c_r$ and $\psi=(PW)^{1/4}\delta R$, \cref{eq:sl} becomes the Schr\"odinger equation
\begin{equation}\label{eq:schr}
-\psi_{xx}+V(x)\psi=\omega^2\psi .
\end{equation}

For $\Phi=0$ and constant $c_r^2$ and $c_t^2$ the potential behaves as
\begin{equation}\label{eq:Vlim}
V\to\frac{2}{x^2}\quad(x\to0),\qquad V\to\frac{\nu}{x^2},\quad \nu=\frac{(2c_t^2+3)(2c_r^2+2c_t^2+3)}{4c_r^4}\quad(x\to\infty).
\end{equation}
The throat is a limit-point end, so only $\psi\propto x^2$, that is $\delta R\propto l^3$, lies in $L^2$. The essential spectrum is $[0,\infty)$ and the number of negative eigenvalues is finite for $c_t^2>-3/2$. The limits follow from \cref{eq:Q1,eq:G} with $N\simeq N'(r_0)(r-r_0)$ near the throat and $N\simeq1-2\Madm/r-r_0^2/r^2$ at large radius, where $x\simeq r/c_r$. A coefficient $2$ of $x^{-2}$ exceeds $3/4$, so the end is limit point. Since $V\to0$, the essential spectrum is $[0,\infty)$. For $c_t^2>-3/2$ one has $\nu>-1/4$ and an inverse-square tail with $\nu>-1/4$ supports only finitely many bound states.

The same $2/x^2$ pole was found for radial perturbations of phantom scalar wormholes \cite{BronnikovKorolyov2017}.

\subsection{Two sectors and the stability criterion}
The self-adjoint problem in $L^2_W$ describes only the odd sector. For it, $\omega^2$ is real, a negative eigenvalue means exponential growth and the number of negative eigenvalues equals the number of zeros of the regular solution at $\omega^2=0$. We count these zeros with the Pr\"ufer angle $\vartheta$, defined by $\psi=\varrho\sin\vartheta$ and $\psi_x=\varrho\cos\vartheta$, which obeys $\vartheta'=\cos^2\vartheta-V\sin^2\vartheta$.

The even sector lies outside $L^2_W$. Its modes are nevertheless smooth solutions of the full linearized Einstein equations, with finite $\delta\Lambda$ and $\delta\rho$ and with exponential decay at large radius when $\omega^2<0$. A solution $\delta R=Y(l)e^{\kappa t}$ of this kind is an instability whatever norm is used to measure it. We compute the even sector as a generalized eigenvalue problem on smooth functions that decay at infinity, allowing complex $\omega^2$. We classify a configuration as unstable if it has a converged growing mode in either sector and as stable against the tested radial modes if it has none. Quasinormal modes are not computed because they do not affect linear stability.

\section{Numerical spectrum}\label{sec:numerics}
All values in this section were computed with NumPy and SciPy for $c_r^2=c_t^2=1/3$ unless stated otherwise.

\subsection{Methods}
The even sector is solved by Chebyshev collocation of \cref{eq:areal} on the variable $d=r-r_0$, mapped to $\xi\in[-1,1)$ by $d=L(1+\xi)/(1-\xi)$, with the regular branch at the throat and $Y\to0$ at infinity. The odd sector uses the same grid with $Y=d^{3/2}F$ and $F$ analytic. As a second method we shoot from the analytic throat branch at $d=d_0$ and from the decaying solution at large radius and match them by their Wronskian at $d=2r_0$. As a third method we evolve the linearized equation $\partial_t^2\delta R=c_r^2(\delta R''+\beta\delta R'+\gamma\delta R)$ in time on a cell-centred grid that spans both sides of the throat, with fourth-order Runge--Kutta steps. The odd sector is also solved as the Schr\"odinger problem \eqref{eq:schr} by second-order finite differences.

\subsection{Spectrum of the benchmark configurations}
\begin{table}[t]
\caption{Throat-breathing mode of the configurations of \cref{tab:bench} for $c_r^2=c_t^2=1/3$. The columns give the eigenvalue from Chebyshev collocation ($N=200$, $L=10r_0$) and from shooting ($d_0=10^{-12}r_0$), the growth rate from Chebyshev collocation and from time evolution ($h=0.02r_0$, uncertainty $10^{-4}$), the number of growing even modes, the minimum of $r^2V$ in the odd sector and the number of odd bound states.}\label{tab:spec}
\begin{ruledtabular}
\begin{tabular}{lccccccc}
Configuration & $\omega^2r_0^2$, collocation & $\omega^2r_0^2$, shooting & $\kappa r_0$ & $\kappa r_0$, time domain & Even modes & $\min r^2V$ & Odd bound states\\
\hline\rule{0pt}{2.6ex}%
B1 & $-1.0232269$ & $-1.0232270$ & $1.011547$ & $1.011548$ & $1$ & $4.51$ & $0$\\
B2 & $-1.0441197$ & $-1.0441197$ & $1.021822$ & $1.021832$ & $1$ & $4.25$ & $0$\\
B3 & $-1.0239771$ & $-1.0239771$ & $1.011918$ & $1.011917$ & $1$ & $4.53$ & $0$\\
B4 & $-1.0424158$ & $-1.0424158$ & $1.020988$ & $1.020999$ & $1$ & $4.25$ & $0$\\
\end{tabular}
\end{ruledtabular}
\end{table}

\Cref{tab:spec} lists the results. Each configuration has exactly one growing mode, located in the even sector. The growth rate lies between $1.0115/r_0$ and $1.0218/r_0$, so the e-folding time is close to the light-crossing time of the throat. The values exceed the weak-response limit $\kappa r_0=1$ of \cref{eq:weak} by about one to two percent. The odd sector has a positive potential and no bound state for all four configurations.

\begin{figure}[t]
\centering
\includegraphics[width=0.92\textwidth]{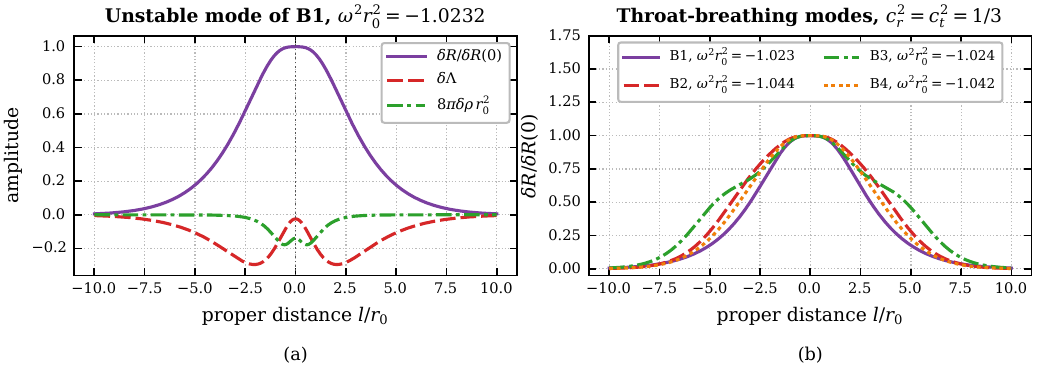}
\caption{(a) Growing mode of B1 across both sides of the throat, showing $\delta R$, $\delta\Lambda$ and $8\pi\delta\rho$. (b) Growing modes of the four configurations, normalized at the throat.}\label{fig:mode}
\end{figure}

\Cref{fig:mode} shows the growing mode. It is even in $l$, its amplitude is largest at the throat and it decays as $e^{-\kappa x}$ on both sides. The perturbations $\delta\Lambda$ and $\delta\rho$ are finite everywhere. The throat therefore expands or contracts as a whole while the two asymptotic regions are hardly affected. The modes of the four configurations are almost indistinguishable, which reflects the small influence of the Einasto sector near the throat.

\subsection{Convergence and independent checks}
\begin{figure}[t]
\centering
\includegraphics[width=0.98\textwidth]{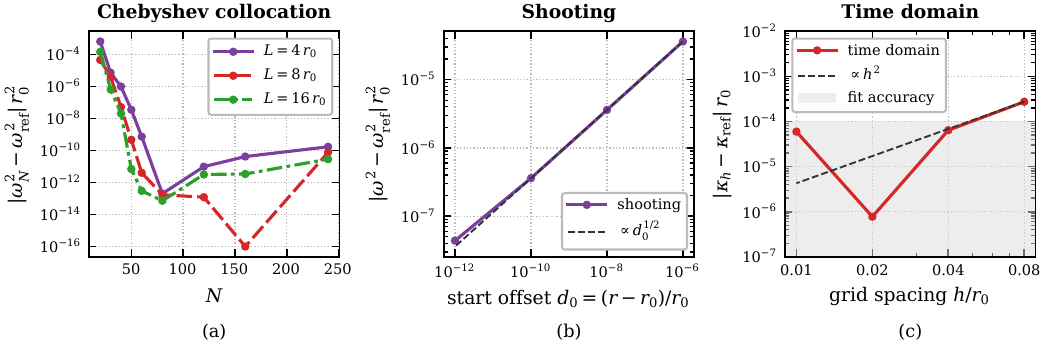}
\caption{Convergence for B1. (a) Difference between the Chebyshev eigenvalue at $N$ points and the reference value for three map parameters $L$. (b) Difference between the shooting eigenvalue and the reference value as a function of the start offset $d_0$. (c) Difference between the growth rate from time evolution and the spectral value as a function of the grid spacing. The dashed line is the $h^2$ trend through the coarsest grid. Below $h=0.04r_0$ the difference is limited by the accuracy of the exponential fit, about $10^{-4}$ (shaded).}\label{fig:conv}
\end{figure}

The reference value for B1 is $\omega^2r_0^2=-1.0232269256$ from $N=160$ points with $L=8r_0$. \Cref{fig:conv}(a) shows exponential convergence in $N$. For $N\ge80$ and $L=4r_0$, $8r_0$ and $16r_0$ all values agree to $2.5\times10^{-10}$, so the result does not depend on the map. The shooting value approaches the reference as $d_0^{1/2}$, from a difference of $3.6\times10^{-5}$ at $d_0=10^{-6}r_0$ to $4.4\times10^{-8}$ at $d_0=10^{-12}r_0$, as \cref{fig:conv}(b) shows. The square root reflects the branch $d^{3/2}$ of the second solution, which a finite start offset does not remove. Moving the matching point from $0.5r_0$ to $5r_0$ changes the shooting value by less than $10^{-10}$. Time evolution gives $\kappa r_0=1.011820$, $1.011611$, $1.011548$ and $1.011487$ for $h=0.08r_0$, $0.04r_0$, $0.02r_0$ and $0.01r_0$. The first two refinements reduce the difference from the spectral value $1.011547$ by about the factor four expected for the second-order scheme. On finer grids the fitted rate scatters by about $6\times10^{-5}$ on either side of the spectral value, which is the accuracy of the exponential fit over $15\le t/r_0\le25$, so the close agreement at $h=0.02r_0$ is partly fortuitous. We therefore quote the time-domain rates with an uncertainty of $10^{-4}$. Doubling or halving the half-width of the evolution domain from $120r_0$ changes the fitted rate by less than $10^{-11}$.

\begin{figure}[t]
\centering
\includegraphics[width=0.92\textwidth]{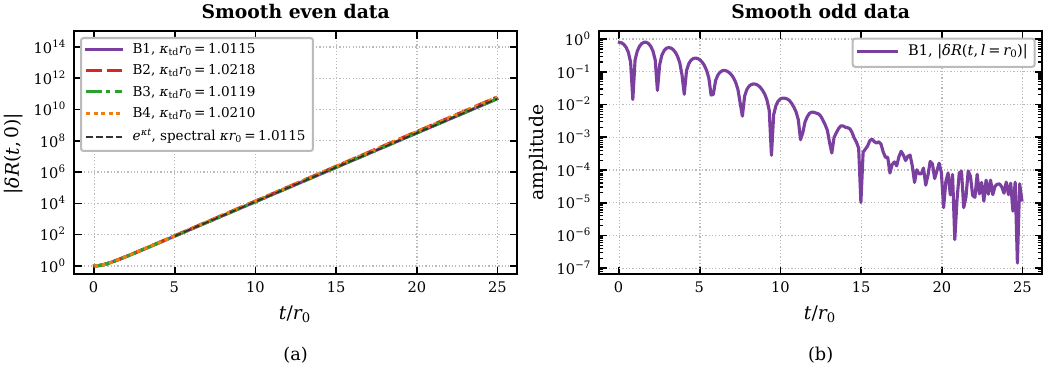}
\caption{Time evolution of the linearized problem. (a) Throat value of $\delta R$ for smooth even initial data and the four configurations, with the spectral growth rate of B1 as a dashed line. (b) Value of $\delta R$ at $l=r_0$ for smooth odd initial data in B1.}\label{fig:td}
\end{figure}

\Cref{fig:td} compares the two sectors in the time domain. Smooth even initial data grow at the spectral rate after a transient of a few light-crossing times. Smooth odd initial data, which keep the throat radius fixed, radiate away and the amplitude at $l=r_0$ stays below $1.2\times10^{-4}$ of its initial value after $t=20r_0$. The odd sector of B1 has no bound state and its lowest finite-difference eigenvalue on $(0,X]$ is positive and decreases as $X^{-2}$, from $0.0143r_0^{-2}$ at $X=100r_0$ to $6.66\times10^{-4}r_0^{-2}$ at $X=400r_0$, as expected for a continuous spectrum.

\subsection{Potential of the throat-preserving sector}
\begin{figure}[t]
\centering
\includegraphics[width=0.92\textwidth]{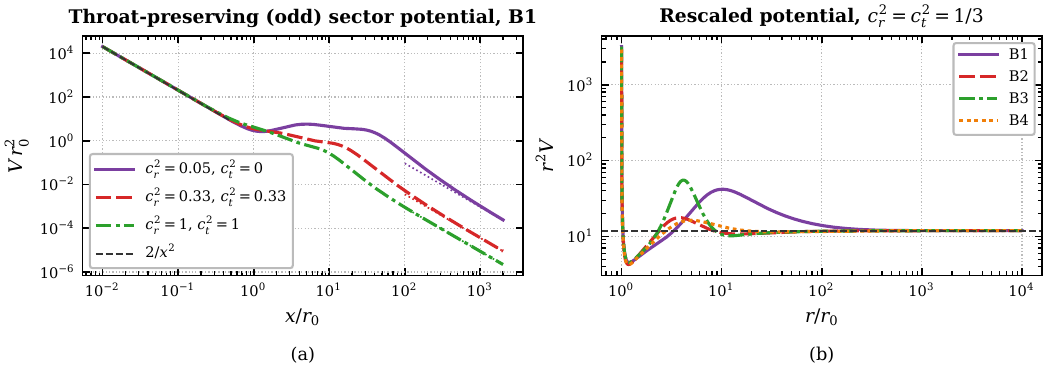}
\caption{(a) Potential of the odd sector of B1 for three closures, with the throat limit $2/x^2$ (dashed) and the asymptotic limits $\nu/x^2$ (dotted). (b) Rescaled potential $r^2V$ for the four configurations of \cref{tab:bench}, with the asymptotic value of \cref{eq:Vlim} as a dashed line.}\label{fig:V}
\end{figure}

\Cref{fig:V}(a) confirms the limits \eqref{eq:Vlim}. The potential follows $2/x^2$ near the throat for every closure and $\nu/x^2$ far away. \Cref{fig:V}(b) shows that $r^2V$ is positive at every radius and approaches $(2c_t^2+3)(2c_r^2+2c_t^2+3)/(4c_r^2)=11.92$ for $c_r^2=c_t^2=1/3$. A positive potential admits no bound state, so the odd sector is stable against the tested radial modes.

\subsection{Dependence on the parameters}
\begin{figure}[t]
\centering
\includegraphics[width=0.98\textwidth]{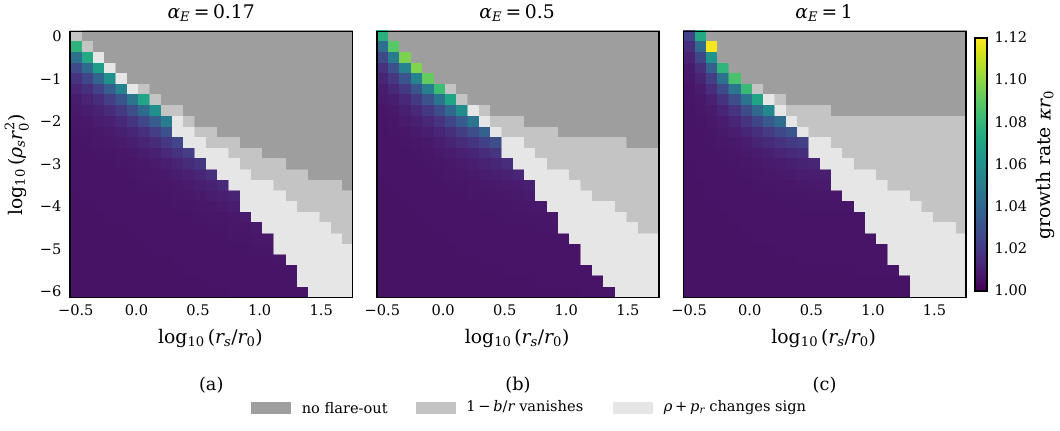}
\caption{Classification of the Einasto parameters for three shape indices. Grey cells are not admissible. The darkest grey marks failure of the flaring-out condition, the middle grey a second zero of $1-b/r$ and the lightest grey a zero of $\rho+p_r$. Coloured cells are admissible and show the growth rate of the throat-breathing mode for $c_r^2=c_t^2=1/3$.}\label{fig:diagram}
\end{figure}

We scanned $25\times25$ values of $\rho_sr_0^2\in[10^{-6},1]$ and $r_s/r_0\in[10^{-0.5},10^{1.7}]$ for $\alpha_E=0.17$, $0.5$ and $1$. \Cref{fig:diagram} shows the result. Of the $625$ points per shape index, $287$, $290$ and $290$ are admissible for $\alpha_E=0.17$, $0.5$ and $1$. The others fail one of the three conditions \eqref{eq:flare}--\eqref{eq:inertia}. For every admissible point and each of the four closures $(c_r^2,c_t^2)=(1/3,1/3)$, $(1,1)$, $(0.05,0)$ and $(0.3,-0.3)$ the even sector has exactly one growing mode, so $3468$ of $3468$ cases are unstable. Over all these cases $\omega^2r_0^2$ lies between $-1.6704$ and $-1.0006$. The odd-sector potential is positive at all of these points.

In a second scan we drew $1500$ admissible backgrounds at random, with $\alpha_E\in[0.1,2]$, $r_s/r_0\in[0.2,50]$ and $\rho_sr_0^2\in[10^{-7},1]$ and four random closures each with $c_r^2\in[0.01,1]$ and $c_t^2\in[-1,1]$. For the $2987$ samples with $c_t^2\ge0$ the odd-sector potential is positive everywhere and no bound state occurs. Among the $3013$ samples with $c_t^2<0$ the potential becomes negative somewhere in $765$ cases and the odd sector has a bound state in $566$ of them, all with $c_t^2\le-0.68$. A strongly negative tangential response therefore adds a second instability, in the odd sector, while $c_t^2\ge0$ leaves that sector stable.

\begin{figure}[t]
\centering
\includegraphics[width=0.92\textwidth]{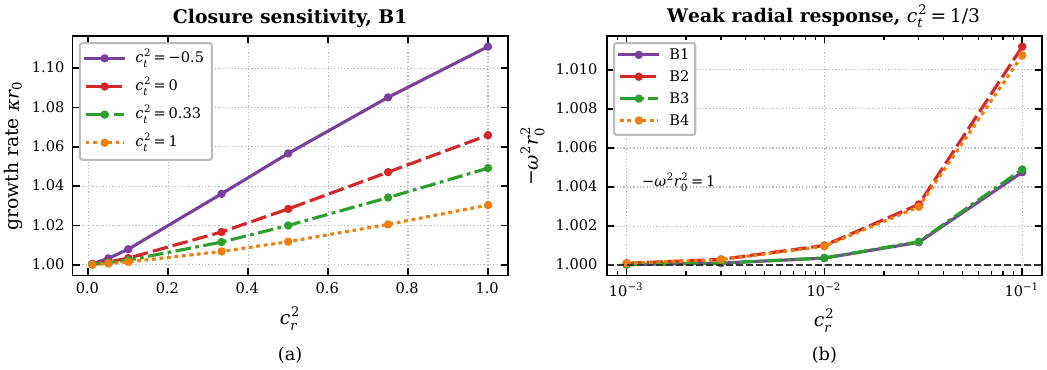}
\caption{(a) Growth rate of B1 as a function of $c_r^2$ for four values of $c_t^2$. (b) Approach of $-\omega^2r_0^2$ to the weak-response limit of \cref{eq:weak} as $c_r^2\to0$ for the four configurations, with $c_t^2=1/3$.}\label{fig:closure}
\end{figure}

\Cref{fig:closure}(a) shows the dependence on the closure for B1. The growth rate increases with $c_r^2$ and decreases with $c_t^2$. Over $0.01\le c_r^2\le1$ and $-0.5\le c_t^2\le1$, $\omega^2r_0^2$ lies between $-1.00024$ and $-1.23430$ and no stable case occurs. A larger radial response thus strengthens the instability in this family, because the term multiplying $c_r^2$ in \cref{eq:throat} has the destabilizing sign for these backgrounds. \Cref{fig:closure}(b) shows that $-\omega^2r_0^2$ tends to one as $c_r^2\to0$ for all four configurations, in agreement with \cref{eq:weak}. At $c_r^2=10^{-3}$ the deviation from one is between $3.5\times10^{-5}$ and $1.0\times10^{-4}$.

\subsection{Classification}
Every admissible configuration that we tested has one smooth growing radial mode with growth rate close to $1/r_0$. We classify the family as unstable. The throat-preserving (odd) sector, which excludes motions of the throat, is stable against the tested radial modes for $c_t^2\ge0$, but this statement does not extend to the wormhole as a whole.

\section{Conclusion}\label{sec:conclusions}
This work has examined whether static wormholes in Einstein gravity, built by a minimal geometric deformation of the Ellis seed with an Einasto density in the decoupled sector, survive smooth radial perturbations. The background was verified from the Einstein tensor and its admissible parameters were determined. The Einasto sector carries a radial tension, the Komar mass vanishes and the ADM mass equals the Einasto mass outside the throat.

The perturbation problem was closed by a local anisotropic response law in the rest frame of the fluid. No barotropic law consistent with the background exists and the separation into seed and decoupled sectors does not hold for the perturbations unless a second response law is specified. In comoving gauge on the proper radial distance the linearized Einstein equations reduce to one master equation whose solutions satisfy all remaining components.

At the throat the master equation has exponents $0$ and $3$. The weighted space $L^2_W$ contains only the second branch and therefore excludes perturbations of the throat radius, although these are regular solutions of the field equations. The exact throat equation \eqref{eq:throat} shows that the radial tension of the throat drives a breathing mode with $\omega^2e^{-2\Phi_0}=-1/r_0^2$ when the radial response is weak, for every symmetric redshift function. For the four benchmark configurations three independent numerical methods give one growing mode with $\kappa r_0$ between $1.0115$ and $1.0218$. The same holds at every admissible point of the parameter scan and for every closure tested. The configurations are therefore unstable. Relative to the pure Ellis wormhole with the same closure, the Einasto sector raises the growth rate by at most 11 percent for $c_r^2=c_t^2=1/3$ and by at most 27 percent over all closures tested.

Several restrictions apply. The redshift function was set to zero in the numerical work, although the throat equation holds for any symmetric $\Phi$. Only reflection-symmetric backgrounds and constant response coefficients were studied and responses that depend on the strain of the areal radius, two-fluid responses and viscous terms were not tested. The analysis is linear and radial, so nonradial modes and the nonlinear fate of the throat, which for the Ellis wormhole is collapse or expansion \cite{ShinkaiHayward2002,Gonzalez2009b}, were not computed. Galactic values of the Einasto parameters give a negligible correction to the seed for any compact throat, so the Einasto sector is relevant here only for compact halos with $\rho_sr_0^2\gtrsim10^{-4}$.

Two directions follow naturally. The decomposition of the seed into phantom dust and a radial magnetic field suggests that the field can supply the restoring force that a fluid lacks, as in the stable example of Ref.~\cite{Bronnikov2013}. The second is to study nonzero redshift functions, which enter the throat equation through $\Phi''(0)$ and responses that depend on the strain of the throat.

\appendix
\section{Comparison with related studies}\label{app:novelty}
\Cref{tab:novelty} sets the present work against the closest earlier studies, listing for each the background, the matter model and the treatment of stability.

\begin{sidewaystable}[p]
\centering\scriptsize
\caption{Comparison with the most closely related studies. ``Static'' means that stability is judged from properties of the static solution alone. The last column states how the present work differs.}\label{tab:novelty}
\sloppy\begin{tabular}{@{}p{2.9cm}p{0.8cm}p{3.3cm}p{2.9cm}p{2.8cm}p{2.0cm}p{2.9cm}p{4.0cm}@{}}
\hline\hline
Reference & Year & Background & Matter model & Stability treatment & Exactness & Main limitation & Present work\\
\hline\rule{0pt}{2.6ex}%
Tello-Ortiz et al.\ \cite{TelloOrtiz2021} & 2021 & MGD Morris--Thorne wormholes & Anisotropic fluid, two sectors & Static & Exact & No dynamics & Linear dynamics of an MGD wormhole\\[3pt]
Almatroud et al.\ \cite{Almatroud2025} & 2025 & MGD with Einasto in the decoupled sector, $\Phi=0$ & Anisotropic fluid, two sectors & Cracking, sound speeds, forces & Exact & Static criteria only & Same assignment, full radial perturbation problem\\[3pt]
Yousaf et al.\ \cite{Yousaf2025profiles} & 2025 & Burkert, Moore and Einasto wormholes & Anisotropic fluid & Static & Exact & No dynamics & Closure, master equation, spectrum\\[3pt]
Rahaman et al.\ \cite{EinastoWH2023} & 2023 & Einasto supported wormholes & Dark matter and monopoles & Static & Exact & No dynamics & Bulk radial modes\\[3pt]
Yousaf et al.\ \cite{Yousaf2026thinshell} & 2026 & Einasto wormhole with thin shell & Shell matter & Thin shell & Exact & Junction surface only & Bulk perturbations without a shell\\[3pt]
Gonz\'alez et al.\ \cite{Gonzalez2009a} & 2009 & Ellis wormhole & Phantom scalar field & Linear radial modes & Numerical & Scalar matter & Anisotropic fluid with MGD\\[3pt]
Bronnikov et al.\ \cite{Bronnikov2012} & 2012 & Phantom scalar wormholes & Phantom scalar field & Radial modes & Numerical & Scalar matter & Fluid closure and throat equation\\[3pt]
Bronnikov et al.\ \cite{Bronnikov2013} & 2013 & Ellis metric & Phantom dust with radial magnetic field & Radial and axial modes & Analytic & Special response law & Pure fluid, unstable\\[3pt]
Cremona et al.\ \cite{Cremona2020} & 2020 & Phantom scalar wormholes & Self-interacting scalar & Gauge-invariant modes & Analytic and numerical & Scalar matter & Comoving gauge for an anisotropic fluid\\
\hline\hline
\end{tabular}
\end{sidewaystable}

\subsection*{Declaration of competing interest}
The authors declare that they have no conflict of interest regarding the publication of this paper.

\subsection*{Data Availability Statement}
No new data were generated or analysed in this study. All results follow directly from the equations derived and described in the article. The scripts used to generate the figures are available from the corresponding author on reasonable request.

\subsection*{ORCID iDs}
M. Rizwan, \url{https://orcid.org/0009-0003-7466-1039}

\subsection*{CRediT authorship contribution statement}
\textbf{Z. Yousaf:} Supervision, Methodology, Validation, Writing -- review \& editing.
\textbf{Abeer M. Albalahi:} Conceptualization, Validation, Formal analysis, Writing -- review \& editing.
\textbf{M. Rizwan:} Conceptualization, Methodology, Formal analysis, Software, Writing -- original draft.
\textbf{Amjad E. Hamza:} Validation, Investigation, Writing -- review \& editing.
\textbf{Akbar Ali:} Validation, Resources, Writing -- review \& editing.

\bibliography{references}

\begin{thebibliography}{37}%
\makeatletter
\providecommand \@ifxundefined [1]{%
 \@ifx{#1\undefined}
}%
\providecommand \@ifnum [1]{%
 \ifnum #1\expandafter \@firstoftwo
 \else \expandafter \@secondoftwo
 \fi
}%
\providecommand \@ifx [1]{%
 \ifx #1\expandafter \@firstoftwo
 \else \expandafter \@secondoftwo
 \fi
}%
\providecommand \natexlab [1]{#1}%
\providecommand \enquote  [1]{``#1''}%
\providecommand \bibnamefont  [1]{#1}%
\providecommand \bibfnamefont [1]{#1}%
\providecommand \citenamefont [1]{#1}%
\providecommand \href@noop [0]{\@secondoftwo}%
\providecommand \href [0]{\begingroup \@sanitize@url \@href}%
\providecommand \@href[1]{\@@startlink{#1}\@@href}%
\providecommand \@@href[1]{\endgroup#1\@@endlink}%
\providecommand \@sanitize@url [0]{\catcode `\\12\catcode `\$12\catcode `\&12\catcode `\#12\catcode `\^12\catcode `\_12\catcode `\%12\relax}%
\providecommand \@@startlink[1]{}%
\providecommand \@@endlink[0]{}%
\providecommand \url  [0]{\begingroup\@sanitize@url \@url }%
\providecommand \@url [1]{\endgroup\@href {#1}{\urlprefix }}%
\providecommand \urlprefix  [0]{URL }%
\providecommand \Eprint [0]{\href }%
\providecommand \doibase [0]{https://doi.org/}%
\providecommand \selectlanguage [0]{\@gobble}%
\providecommand \bibinfo  [0]{\@secondoftwo}%
\providecommand \bibfield  [0]{\@secondoftwo}%
\providecommand \translation [1]{[#1]}%
\providecommand \BibitemOpen [0]{}%
\providecommand \bibitemStop [0]{}%
\providecommand \bibitemNoStop [0]{.\EOS\space}%
\providecommand \EOS [0]{\spacefactor3000\relax}%
\providecommand \BibitemShut  [1]{\csname bibitem#1\endcsname}%
\let\auto@bib@innerbib\@empty
\bibitem [{\citenamefont {Morris}\ and\ \citenamefont {Thorne}(1988)}]{MorrisThorne1988}%
  \BibitemOpen
  \bibfield  {author} {\bibinfo {author} {\bibfnamefont {M.~S.}\ \bibnamefont {Morris}}\ and\ \bibinfo {author} {\bibfnamefont {K.~S.}\ \bibnamefont {Thorne}},\ }\href {https://doi.org/10.1119/1.15620} {\bibfield  {journal} {\bibinfo  {journal} {Am. J. Phys.}\ }\textbf {\bibinfo {volume} {56}},\ \bibinfo {pages} {395} (\bibinfo {year} {1988})}\BibitemShut {NoStop}%
\bibitem [{\citenamefont {Morris}\ \emph {et~al.}(1988)\citenamefont {Morris}, \citenamefont {Thorne},\ and\ \citenamefont {Yurtsever}}]{MTY1988}%
  \BibitemOpen
  \bibfield  {author} {\bibinfo {author} {\bibfnamefont {M.~S.}\ \bibnamefont {Morris}}, \bibinfo {author} {\bibfnamefont {K.~S.}\ \bibnamefont {Thorne}},\ and\ \bibinfo {author} {\bibfnamefont {U.}~\bibnamefont {Yurtsever}},\ }\href {https://doi.org/10.1103/PhysRevLett.61.1446} {\bibfield  {journal} {\bibinfo  {journal} {Phys. Rev. Lett.}\ }\textbf {\bibinfo {volume} {61}},\ \bibinfo {pages} {1446} (\bibinfo {year} {1988})}\BibitemShut {NoStop}%
\bibitem [{\citenamefont {Ellis}(1973)}]{Ellis1973}%
  \BibitemOpen
  \bibfield  {author} {\bibinfo {author} {\bibfnamefont {H.~G.}\ \bibnamefont {Ellis}},\ }\href {https://doi.org/10.1063/1.1666161} {\bibfield  {journal} {\bibinfo  {journal} {J. Math. Phys.}\ }\textbf {\bibinfo {volume} {14}},\ \bibinfo {pages} {104} (\bibinfo {year} {1973})}\BibitemShut {NoStop}%
\bibitem [{\citenamefont {Bronnikov}(1973)}]{Bronnikov1973}%
  \BibitemOpen
  \bibfield  {author} {\bibinfo {author} {\bibfnamefont {K.~A.}\ \bibnamefont {Bronnikov}},\ }\href@noop {} {\bibfield  {journal} {\bibinfo  {journal} {Acta Phys. Polon. B}\ }\textbf {\bibinfo {volume} {4}},\ \bibinfo {pages} {251} (\bibinfo {year} {1973})}\BibitemShut {NoStop}%
\bibitem [{\citenamefont {Hochberg}\ and\ \citenamefont {Visser}(1997)}]{HochbergVisser1997}%
  \BibitemOpen
  \bibfield  {author} {\bibinfo {author} {\bibfnamefont {D.}~\bibnamefont {Hochberg}}\ and\ \bibinfo {author} {\bibfnamefont {M.}~\bibnamefont {Visser}},\ }\href {https://doi.org/10.1103/PhysRevD.56.4745} {\bibfield  {journal} {\bibinfo  {journal} {Phys. Rev. D}\ }\textbf {\bibinfo {volume} {56}},\ \bibinfo {pages} {4745} (\bibinfo {year} {1997})}\BibitemShut {NoStop}%
\bibitem [{\citenamefont {Visser}(1995)}]{Visser1995}%
  \BibitemOpen
  \bibfield  {author} {\bibinfo {author} {\bibfnamefont {M.}~\bibnamefont {Visser}},\ }\href@noop {} {\emph {\bibinfo {title} {{Lorentzian Wormholes: From Einstein to Hawking}}}}\ (\bibinfo  {publisher} {AIP Press},\ \bibinfo {address} {Woodbury, NY},\ \bibinfo {year} {1995})\BibitemShut {NoStop}%
\bibitem [{\citenamefont {Einasto}(1965)}]{Einasto1965}%
  \BibitemOpen
  \bibfield  {author} {\bibinfo {author} {\bibfnamefont {J.}~\bibnamefont {Einasto}},\ }\href@noop {} {\bibfield  {journal} {\bibinfo  {journal} {Trudy Astrofiz. Inst. Alma-Ata}\ }\textbf {\bibinfo {volume} {5}},\ \bibinfo {pages} {87} (\bibinfo {year} {1965})}\BibitemShut {NoStop}%
\bibitem [{\citenamefont {Navarro}\ \emph {et~al.}(2004)\citenamefont {Navarro}, \citenamefont {Hayashi}, \citenamefont {Power}, \citenamefont {Jenkins}, \citenamefont {Frenk}, \citenamefont {White}, \citenamefont {Springel}, \citenamefont {Stadel},\ and\ \citenamefont {Quinn}}]{Navarro2004}%
  \BibitemOpen
  \bibfield  {author} {\bibinfo {author} {\bibfnamefont {J.~F.}\ \bibnamefont {Navarro}}, \bibinfo {author} {\bibfnamefont {E.}~\bibnamefont {Hayashi}}, \bibinfo {author} {\bibfnamefont {C.}~\bibnamefont {Power}}, \bibinfo {author} {\bibfnamefont {A.~R.}\ \bibnamefont {Jenkins}}, \bibinfo {author} {\bibfnamefont {C.~S.}\ \bibnamefont {Frenk}}, \bibinfo {author} {\bibfnamefont {S.~D.~M.}\ \bibnamefont {White}}, \bibinfo {author} {\bibfnamefont {V.}~\bibnamefont {Springel}}, \bibinfo {author} {\bibfnamefont {J.}~\bibnamefont {Stadel}},\ and\ \bibinfo {author} {\bibfnamefont {T.~R.}\ \bibnamefont {Quinn}},\ }\href {https://doi.org/10.1111/j.1365-2966.2004.07586.x} {\bibfield  {journal} {\bibinfo  {journal} {Mon. Not. R. Astron. Soc.}\ }\textbf {\bibinfo {volume} {349}},\ \bibinfo {pages} {1039} (\bibinfo {year} {2004})}\BibitemShut {NoStop}%
\bibitem [{\citenamefont {Merritt}\ \emph {et~al.}(2006)\citenamefont {Merritt}, \citenamefont {Graham}, \citenamefont {Moore}, \citenamefont {Diemand},\ and\ \citenamefont {Terzić}}]{Merritt2006}%
  \BibitemOpen
  \bibfield  {author} {\bibinfo {author} {\bibfnamefont {D.}~\bibnamefont {Merritt}}, \bibinfo {author} {\bibfnamefont {A.}~\bibnamefont {Graham}}, \bibinfo {author} {\bibfnamefont {B.}~\bibnamefont {Moore}}, \bibinfo {author} {\bibfnamefont {J.}~\bibnamefont {Diemand}},\ and\ \bibinfo {author} {\bibfnamefont {B.}~\bibnamefont {Terzić}},\ }\href {https://doi.org/10.1086/508988} {\bibfield  {journal} {\bibinfo  {journal} {Astron. J.}\ }\textbf {\bibinfo {volume} {132}},\ \bibinfo {pages} {2685} (\bibinfo {year} {2006})}\BibitemShut {NoStop}%
\bibitem [{\citenamefont {Retana-Montenegro}\ \emph {et~al.}(2012)\citenamefont {Retana-Montenegro}, \citenamefont {{Van Hese}}, \citenamefont {Gentile}, \citenamefont {Baes},\ and\ \citenamefont {Frutos-Alfaro}}]{Retana2012}%
  \BibitemOpen
  \bibfield  {author} {\bibinfo {author} {\bibfnamefont {E.}~\bibnamefont {Retana-Montenegro}}, \bibinfo {author} {\bibfnamefont {E.}~\bibnamefont {{Van Hese}}}, \bibinfo {author} {\bibfnamefont {G.}~\bibnamefont {Gentile}}, \bibinfo {author} {\bibfnamefont {M.}~\bibnamefont {Baes}},\ and\ \bibinfo {author} {\bibfnamefont {F.}~\bibnamefont {Frutos-Alfaro}},\ }\href {https://doi.org/10.1051/0004-6361/201118543} {\bibfield  {journal} {\bibinfo  {journal} {Astron. Astrophys.}\ }\textbf {\bibinfo {volume} {540}},\ \bibinfo {pages} {A70} (\bibinfo {year} {2012})}\BibitemShut {NoStop}%
\bibitem [{\citenamefont {Rahaman}\ \emph {et~al.}(2023)\citenamefont {Rahaman}, \citenamefont {Samanta}, \citenamefont {Sarkar}, \citenamefont {Raychaudhuri},\ and\ \citenamefont {Sen}}]{EinastoWH2023}%
  \BibitemOpen
  \bibfield  {author} {\bibinfo {author} {\bibfnamefont {F.}~\bibnamefont {Rahaman}}, \bibinfo {author} {\bibfnamefont {B.}~\bibnamefont {Samanta}}, \bibinfo {author} {\bibfnamefont {N.}~\bibnamefont {Sarkar}}, \bibinfo {author} {\bibfnamefont {B.}~\bibnamefont {Raychaudhuri}},\ and\ \bibinfo {author} {\bibfnamefont {B.}~\bibnamefont {Sen}},\ }\href {https://doi.org/10.1140/epjc/s10052-023-11456-4} {\bibfield  {journal} {\bibinfo  {journal} {Eur. Phys. J. C}\ }\textbf {\bibinfo {volume} {83}},\ \bibinfo {pages} {395} (\bibinfo {year} {2023})}\BibitemShut {NoStop}%
\bibitem [{\citenamefont {Naseer}\ \emph {et~al.}(2024)\citenamefont {Naseer}, \citenamefont {Sharif}, \citenamefont {Faiza},\ and\ \citenamefont {Dayanandan}}]{EinastoFRT2024}%
  \BibitemOpen
  \bibfield  {author} {\bibinfo {author} {\bibfnamefont {T.}~\bibnamefont {Naseer}}, \bibinfo {author} {\bibfnamefont {M.}~\bibnamefont {Sharif}}, \bibinfo {author} {\bibfnamefont {M.}~\bibnamefont {Faiza}},\ and\ \bibinfo {author} {\bibfnamefont {B.}~\bibnamefont {Dayanandan}},\ }\href {https://doi.org/10.1140/epjc/s10052-024-13561-4} {\bibfield  {journal} {\bibinfo  {journal} {Eur. Phys. J. C}\ }\textbf {\bibinfo {volume} {84}},\ \bibinfo {pages} {1187} (\bibinfo {year} {2024})}\BibitemShut {NoStop}%
\bibitem [{\citenamefont {Yousaf}\ \emph {et~al.}(2025)\citenamefont {Yousaf}, \citenamefont {Rizwan}, \citenamefont {Alshammari}, \citenamefont {Almatroud}, \citenamefont {Alshammari},\ and\ \citenamefont {Al-sawalha}}]{Yousaf2025profiles}%
  \BibitemOpen
  \bibfield  {author} {\bibinfo {author} {\bibfnamefont {Z.}~\bibnamefont {Yousaf}}, \bibinfo {author} {\bibfnamefont {M.}~\bibnamefont {Rizwan}}, \bibinfo {author} {\bibfnamefont {M.}~\bibnamefont {Alshammari}}, \bibinfo {author} {\bibfnamefont {O.~A.}\ \bibnamefont {Almatroud}}, \bibinfo {author} {\bibfnamefont {S.}~\bibnamefont {Alshammari}},\ and\ \bibinfo {author} {\bibfnamefont {M.~M.}\ \bibnamefont {Al-sawalha}},\ }\href {https://doi.org/10.1140/epjc/s10052-025-14740-7} {\bibfield  {journal} {\bibinfo  {journal} {Eur. Phys. J. C}\ }\textbf {\bibinfo {volume} {85}},\ \bibinfo {pages} {998} (\bibinfo {year} {2025})}\BibitemShut {NoStop}%
\bibitem [{\citenamefont {Yousaf}\ \emph {et~al.}(2026{\natexlab{a}})\citenamefont {Yousaf}, \citenamefont {Alshammari}, \citenamefont {Rizwan}, \citenamefont {Rayimbaev}, \citenamefont {Akhmedov},\ and\ \citenamefont {Bhatti}}]{Yousaf2026PDU}%
  \BibitemOpen
  \bibfield  {author} {\bibinfo {author} {\bibfnamefont {Z.}~\bibnamefont {Yousaf}}, \bibinfo {author} {\bibfnamefont {M.}~\bibnamefont {Alshammari}}, \bibinfo {author} {\bibfnamefont {M.}~\bibnamefont {Rizwan}}, \bibinfo {author} {\bibfnamefont {J.}~\bibnamefont {Rayimbaev}}, \bibinfo {author} {\bibfnamefont {M.}~\bibnamefont {Akhmedov}},\ and\ \bibinfo {author} {\bibfnamefont {M.~Z.}\ \bibnamefont {Bhatti}},\ }\href {https://doi.org/10.1016/j.dark.2026.102269} {\bibfield  {journal} {\bibinfo  {journal} {Phys. Dark Univ.}\ }\textbf {\bibinfo {volume} {52}},\ \bibinfo {pages} {102269} (\bibinfo {year} {2026}{\natexlab{a}})}\BibitemShut {NoStop}%
\bibitem [{\citenamefont {Ovalle}(2008)}]{Ovalle2008}%
  \BibitemOpen
  \bibfield  {author} {\bibinfo {author} {\bibfnamefont {J.}~\bibnamefont {Ovalle}},\ }\href {https://doi.org/10.1142/s0217732308027011} {\bibfield  {journal} {\bibinfo  {journal} {Mod. Phys. Lett. A}\ }\textbf {\bibinfo {volume} {23}},\ \bibinfo {pages} {3247} (\bibinfo {year} {2008})}\BibitemShut {NoStop}%
\bibitem [{\citenamefont {Casadio}\ \emph {et~al.}(2015)\citenamefont {Casadio}, \citenamefont {Ovalle},\ and\ \citenamefont {da~Rocha}}]{Casadio2015}%
  \BibitemOpen
  \bibfield  {author} {\bibinfo {author} {\bibfnamefont {R.}~\bibnamefont {Casadio}}, \bibinfo {author} {\bibfnamefont {J.}~\bibnamefont {Ovalle}},\ and\ \bibinfo {author} {\bibfnamefont {R.}~\bibnamefont {da~Rocha}},\ }\href {https://doi.org/10.1088/0264-9381/32/21/215020} {\bibfield  {journal} {\bibinfo  {journal} {Class. Quantum Grav.}\ }\textbf {\bibinfo {volume} {32}},\ \bibinfo {pages} {215020} (\bibinfo {year} {2015})}\BibitemShut {NoStop}%
\bibitem [{\citenamefont {Ovalle}(2017)}]{Ovalle2017}%
  \BibitemOpen
  \bibfield  {author} {\bibinfo {author} {\bibfnamefont {J.}~\bibnamefont {Ovalle}},\ }\href {https://doi.org/10.1103/PhysRevD.95.104019} {\bibfield  {journal} {\bibinfo  {journal} {Phys. Rev. D}\ }\textbf {\bibinfo {volume} {95}},\ \bibinfo {pages} {104019} (\bibinfo {year} {2017})}\BibitemShut {NoStop}%
\bibitem [{\citenamefont {Ovalle}\ \emph {et~al.}(2018)\citenamefont {Ovalle}, \citenamefont {Casadio}, \citenamefont {da~Rocha},\ and\ \citenamefont {Sotomayor}}]{Ovalle2018}%
  \BibitemOpen
  \bibfield  {author} {\bibinfo {author} {\bibfnamefont {J.}~\bibnamefont {Ovalle}}, \bibinfo {author} {\bibfnamefont {R.}~\bibnamefont {Casadio}}, \bibinfo {author} {\bibfnamefont {R.}~\bibnamefont {da~Rocha}},\ and\ \bibinfo {author} {\bibfnamefont {A.}~\bibnamefont {Sotomayor}},\ }\href {https://doi.org/10.1140/epjc/s10052-018-5606-6} {\bibfield  {journal} {\bibinfo  {journal} {Eur. Phys. J. C}\ }\textbf {\bibinfo {volume} {78}},\ \bibinfo {pages} {122} (\bibinfo {year} {2018})}\BibitemShut {NoStop}%
\bibitem [{\citenamefont {Tello-Ortiz}\ \emph {et~al.}(2021)\citenamefont {Tello-Ortiz}, \citenamefont {Maurya},\ and\ \citenamefont {Bargue{\~n}o}}]{TelloOrtiz2021}%
  \BibitemOpen
  \bibfield  {author} {\bibinfo {author} {\bibfnamefont {F.}~\bibnamefont {Tello-Ortiz}}, \bibinfo {author} {\bibfnamefont {S.~K.}\ \bibnamefont {Maurya}},\ and\ \bibinfo {author} {\bibfnamefont {P.}~\bibnamefont {Bargue{\~n}o}},\ }\href {https://doi.org/10.1140/epjc/s10052-021-09179-5} {\bibfield  {journal} {\bibinfo  {journal} {Eur. Phys. J. C}\ }\textbf {\bibinfo {volume} {81}},\ \bibinfo {pages} {426} (\bibinfo {year} {2021})}\BibitemShut {NoStop}%
\bibitem [{\citenamefont {Panyasiripan}\ \emph {et~al.}(2024)\citenamefont {Panyasiripan}, \citenamefont {Kaewkhao}, \citenamefont {Channuie},\ and\ \citenamefont {{\"O}vg{\"u}n}}]{Panyasiripan2024}%
  \BibitemOpen
  \bibfield  {author} {\bibinfo {author} {\bibfnamefont {P.}~\bibnamefont {Panyasiripan}}, \bibinfo {author} {\bibfnamefont {N.}~\bibnamefont {Kaewkhao}}, \bibinfo {author} {\bibfnamefont {P.}~\bibnamefont {Channuie}},\ and\ \bibinfo {author} {\bibfnamefont {A.}~\bibnamefont {{\"O}vg{\"u}n}},\ }\href {https://doi.org/10.1016/j.nuclphysb.2024.116563} {\bibfield  {journal} {\bibinfo  {journal} {Nucl. Phys. B}\ }\textbf {\bibinfo {volume} {1004}},\ \bibinfo {pages} {116563} (\bibinfo {year} {2024})}\BibitemShut {NoStop}%
\bibitem [{\citenamefont {Alshammari}\ \emph {et~al.}(2026)\citenamefont {Alshammari}, \citenamefont {Rizwan}, \citenamefont {Almatroud}, \citenamefont {Bhatti}, \citenamefont {Alshammari},\ and\ \citenamefont {Yousaf}}]{Alshammari2026PDU}%
  \BibitemOpen
  \bibfield  {author} {\bibinfo {author} {\bibfnamefont {M.}~\bibnamefont {Alshammari}}, \bibinfo {author} {\bibfnamefont {M.}~\bibnamefont {Rizwan}}, \bibinfo {author} {\bibfnamefont {O.~A.}\ \bibnamefont {Almatroud}}, \bibinfo {author} {\bibfnamefont {M.~Z.}\ \bibnamefont {Bhatti}}, \bibinfo {author} {\bibfnamefont {S.}~\bibnamefont {Alshammari}},\ and\ \bibinfo {author} {\bibfnamefont {Z.}~\bibnamefont {Yousaf}},\ }\href {https://doi.org/10.1016/j.dark.2026.102219} {\bibfield  {journal} {\bibinfo  {journal} {Phys. Dark Univ.}\ }\textbf {\bibinfo {volume} {51}},\ \bibinfo {pages} {102219} (\bibinfo {year} {2026})}\BibitemShut {NoStop}%
\bibitem [{\citenamefont {Almatroud}\ \emph {et~al.}(2025)\citenamefont {Almatroud}, \citenamefont {Rizwan}, \citenamefont {Alshammari}, \citenamefont {Bhatti}, \citenamefont {Alshammari},\ and\ \citenamefont {Yousaf}}]{Almatroud2025}%
  \BibitemOpen
  \bibfield  {author} {\bibinfo {author} {\bibfnamefont {O.~A.}\ \bibnamefont {Almatroud}}, \bibinfo {author} {\bibfnamefont {M.}~\bibnamefont {Rizwan}}, \bibinfo {author} {\bibfnamefont {M.}~\bibnamefont {Alshammari}}, \bibinfo {author} {\bibfnamefont {M.~Z.}\ \bibnamefont {Bhatti}}, \bibinfo {author} {\bibfnamefont {S.}~\bibnamefont {Alshammari}},\ and\ \bibinfo {author} {\bibfnamefont {Z.}~\bibnamefont {Yousaf}},\ }\href {https://doi.org/10.1140/epjc/s10052-025-15034-8} {\bibfield  {journal} {\bibinfo  {journal} {Eur. Phys. J. C}\ }\textbf {\bibinfo {volume} {85}},\ \bibinfo {pages} {1285} (\bibinfo {year} {2025})}\BibitemShut {NoStop}%
\bibitem [{\citenamefont {Poisson}\ and\ \citenamefont {Visser}(1995)}]{PoissonVisser1995}%
  \BibitemOpen
  \bibfield  {author} {\bibinfo {author} {\bibfnamefont {E.}~\bibnamefont {Poisson}}\ and\ \bibinfo {author} {\bibfnamefont {M.}~\bibnamefont {Visser}},\ }\href {https://doi.org/10.1103/PhysRevD.52.7318} {\bibfield  {journal} {\bibinfo  {journal} {Phys. Rev. D}\ }\textbf {\bibinfo {volume} {52}},\ \bibinfo {pages} {7318} (\bibinfo {year} {1995})}\BibitemShut {NoStop}%
\bibitem [{\citenamefont {Yousaf}\ \emph {et~al.}(2026{\natexlab{b}})\citenamefont {Yousaf}, \citenamefont {Javed}, \citenamefont {Rakhimova}, \citenamefont {Botirov},\ and\ \citenamefont {Atamurotov}}]{Yousaf2026thinshell}%
  \BibitemOpen
  \bibfield  {author} {\bibinfo {author} {\bibfnamefont {M.}~\bibnamefont {Yousaf}}, \bibinfo {author} {\bibfnamefont {F.}~\bibnamefont {Javed}}, \bibinfo {author} {\bibfnamefont {G.}~\bibnamefont {Rakhimova}}, \bibinfo {author} {\bibfnamefont {F.}~\bibnamefont {Botirov}},\ and\ \bibinfo {author} {\bibfnamefont {F.}~\bibnamefont {Atamurotov}},\ }\href@noop {} {\bibinfo {title} {{Dynamical Structure of Einasto Dark Matter Wormholes: Thin-Shell Stability and Particle Transitions}}} (\bibinfo {year} {2026}{\natexlab{b}}),\ \Eprint {https://arxiv.org/abs/2609.15140} {arXiv:2609.15140 [gr-qc]} \BibitemShut {NoStop}%
\bibitem [{\citenamefont {Gonz{\'a}lez}\ \emph {et~al.}(2009{\natexlab{a}})\citenamefont {Gonz{\'a}lez}, \citenamefont {Guzm{\'a}n},\ and\ \citenamefont {Sarbach}}]{Gonzalez2009a}%
  \BibitemOpen
  \bibfield  {author} {\bibinfo {author} {\bibfnamefont {J.~A.}\ \bibnamefont {Gonz{\'a}lez}}, \bibinfo {author} {\bibfnamefont {F.~S.}\ \bibnamefont {Guzm{\'a}n}},\ and\ \bibinfo {author} {\bibfnamefont {O.}~\bibnamefont {Sarbach}},\ }\href {https://doi.org/10.1088/0264-9381/26/1/015010} {\bibfield  {journal} {\bibinfo  {journal} {Class. Quantum Grav.}\ }\textbf {\bibinfo {volume} {26}},\ \bibinfo {pages} {015010} (\bibinfo {year} {2009}{\natexlab{a}})}\BibitemShut {NoStop}%
\bibitem [{\citenamefont {Gonz{\'a}lez}\ \emph {et~al.}(2009{\natexlab{b}})\citenamefont {Gonz{\'a}lez}, \citenamefont {Guzm{\'a}n},\ and\ \citenamefont {Sarbach}}]{Gonzalez2009b}%
  \BibitemOpen
  \bibfield  {author} {\bibinfo {author} {\bibfnamefont {J.~A.}\ \bibnamefont {Gonz{\'a}lez}}, \bibinfo {author} {\bibfnamefont {F.~S.}\ \bibnamefont {Guzm{\'a}n}},\ and\ \bibinfo {author} {\bibfnamefont {O.}~\bibnamefont {Sarbach}},\ }\href {https://doi.org/10.1088/0264-9381/26/1/015011} {\bibfield  {journal} {\bibinfo  {journal} {Class. Quantum Grav.}\ }\textbf {\bibinfo {volume} {26}},\ \bibinfo {pages} {015011} (\bibinfo {year} {2009}{\natexlab{b}})}\BibitemShut {NoStop}%
\bibitem [{\citenamefont {Shinkai}\ and\ \citenamefont {Hayward}(2002)}]{ShinkaiHayward2002}%
  \BibitemOpen
  \bibfield  {author} {\bibinfo {author} {\bibfnamefont {H.-a.}\ \bibnamefont {Shinkai}}\ and\ \bibinfo {author} {\bibfnamefont {S.~A.}\ \bibnamefont {Hayward}},\ }\href {https://doi.org/10.1103/PhysRevD.66.044005} {\bibfield  {journal} {\bibinfo  {journal} {Phys. Rev. D}\ }\textbf {\bibinfo {volume} {66}},\ \bibinfo {pages} {044005} (\bibinfo {year} {2002})}\BibitemShut {NoStop}%
\bibitem [{\citenamefont {Bronnikov}\ \emph {et~al.}(2012)\citenamefont {Bronnikov}, \citenamefont {Konoplya},\ and\ \citenamefont {Zhidenko}}]{Bronnikov2012}%
  \BibitemOpen
  \bibfield  {author} {\bibinfo {author} {\bibfnamefont {K.~A.}\ \bibnamefont {Bronnikov}}, \bibinfo {author} {\bibfnamefont {R.~A.}\ \bibnamefont {Konoplya}},\ and\ \bibinfo {author} {\bibfnamefont {A.}~\bibnamefont {Zhidenko}},\ }\href {https://doi.org/10.1103/PhysRevD.86.024028} {\bibfield  {journal} {\bibinfo  {journal} {Phys. Rev. D}\ }\textbf {\bibinfo {volume} {86}},\ \bibinfo {pages} {024028} (\bibinfo {year} {2012})}\BibitemShut {NoStop}%
\bibitem [{\citenamefont {Cremona}\ \emph {et~al.}(2020)\citenamefont {Cremona}, \citenamefont {Pizzocchero},\ and\ \citenamefont {Sarbach}}]{Cremona2020}%
  \BibitemOpen
  \bibfield  {author} {\bibinfo {author} {\bibfnamefont {F.}~\bibnamefont {Cremona}}, \bibinfo {author} {\bibfnamefont {L.}~\bibnamefont {Pizzocchero}},\ and\ \bibinfo {author} {\bibfnamefont {O.}~\bibnamefont {Sarbach}},\ }\href {https://doi.org/10.1103/PhysRevD.101.104061} {\bibfield  {journal} {\bibinfo  {journal} {Phys. Rev. D}\ }\textbf {\bibinfo {volume} {101}},\ \bibinfo {pages} {104061} (\bibinfo {year} {2020})}\BibitemShut {NoStop}%
\bibitem [{\citenamefont {Bronnikov}\ and\ \citenamefont {Korolyov}(2017)}]{BronnikovKorolyov2017}%
  \BibitemOpen
  \bibfield  {author} {\bibinfo {author} {\bibfnamefont {K.~A.}\ \bibnamefont {Bronnikov}}\ and\ \bibinfo {author} {\bibfnamefont {P.~A.}\ \bibnamefont {Korolyov}},\ }\href {https://doi.org/10.1134/s0202289317030021} {\bibfield  {journal} {\bibinfo  {journal} {Grav. Cosmol.}\ }\textbf {\bibinfo {volume} {23}},\ \bibinfo {pages} {273} (\bibinfo {year} {2017})}\BibitemShut {NoStop}%
\bibitem [{\citenamefont {Bronnikov}\ \emph {et~al.}(2013)\citenamefont {Bronnikov}, \citenamefont {Lipatova}, \citenamefont {Novikov},\ and\ \citenamefont {Shatskiy}}]{Bronnikov2013}%
  \BibitemOpen
  \bibfield  {author} {\bibinfo {author} {\bibfnamefont {K.~A.}\ \bibnamefont {Bronnikov}}, \bibinfo {author} {\bibfnamefont {L.~N.}\ \bibnamefont {Lipatova}}, \bibinfo {author} {\bibfnamefont {I.~D.}\ \bibnamefont {Novikov}},\ and\ \bibinfo {author} {\bibfnamefont {A.~A.}\ \bibnamefont {Shatskiy}},\ }\href {https://doi.org/10.1134/S0202289313040038} {\bibfield  {journal} {\bibinfo  {journal} {Grav. Cosmol.}\ }\textbf {\bibinfo {volume} {19}},\ \bibinfo {pages} {269} (\bibinfo {year} {2013})}\BibitemShut {NoStop}%
\bibitem [{\citenamefont {Kanti}\ \emph {et~al.}(2012)\citenamefont {Kanti}, \citenamefont {Kleihaus},\ and\ \citenamefont {Kunz}}]{Kanti2012}%
  \BibitemOpen
  \bibfield  {author} {\bibinfo {author} {\bibfnamefont {P.}~\bibnamefont {Kanti}}, \bibinfo {author} {\bibfnamefont {B.}~\bibnamefont {Kleihaus}},\ and\ \bibinfo {author} {\bibfnamefont {J.}~\bibnamefont {Kunz}},\ }\href {https://doi.org/10.1103/physrevd.85.044007} {\bibfield  {journal} {\bibinfo  {journal} {Phys. Rev. D}\ }\textbf {\bibinfo {volume} {85}},\ \bibinfo {pages} {044007} (\bibinfo {year} {2012})}\BibitemShut {NoStop}%
\bibitem [{\citenamefont {Franciolini}\ \emph {et~al.}(2019)\citenamefont {Franciolini}, \citenamefont {Hui}, \citenamefont {Penco}, \citenamefont {Santoni},\ and\ \citenamefont {Trincherini}}]{Franciolini2019}%
  \BibitemOpen
  \bibfield  {author} {\bibinfo {author} {\bibfnamefont {G.}~\bibnamefont {Franciolini}}, \bibinfo {author} {\bibfnamefont {L.}~\bibnamefont {Hui}}, \bibinfo {author} {\bibfnamefont {R.}~\bibnamefont {Penco}}, \bibinfo {author} {\bibfnamefont {L.}~\bibnamefont {Santoni}},\ and\ \bibinfo {author} {\bibfnamefont {E.}~\bibnamefont {Trincherini}},\ }\href {https://doi.org/10.1007/JHEP01(2019)221} {\bibfield  {journal} {\bibinfo  {journal} {J. High Energy Phys.}\ }\textbf {\bibinfo {volume} {2019}}\bibinfo  {number} { (1)},\ \bibinfo {pages} {221}}\BibitemShut {NoStop}%
\bibitem [{\citenamefont {Dzhunushaliev}\ \emph {et~al.}(2013)\citenamefont {Dzhunushaliev}, \citenamefont {Folomeev}, \citenamefont {Kleihaus}, \citenamefont {Kunz},\ and\ \citenamefont {Radu}}]{Dzhunushaliev2013}%
  \BibitemOpen
\bibfield  {number} {  }\bibfield  {author} {\bibinfo {author} {\bibfnamefont {V.}~\bibnamefont {Dzhunushaliev}}, \bibinfo {author} {\bibfnamefont {V.}~\bibnamefont {Folomeev}}, \bibinfo {author} {\bibfnamefont {B.}~\bibnamefont {Kleihaus}}, \bibinfo {author} {\bibfnamefont {J.}~\bibnamefont {Kunz}},\ and\ \bibinfo {author} {\bibfnamefont {E.}~\bibnamefont {Radu}},\ }\href {https://doi.org/10.1103/physrevd.88.124028} {\bibfield  {journal} {\bibinfo  {journal} {Phys. Rev. D}\ }\textbf {\bibinfo {volume} {88}},\ \bibinfo {pages} {124028} (\bibinfo {year} {2013})}\BibitemShut {NoStop}%
\bibitem [{\citenamefont {Azad}\ \emph {et~al.}(2024)\citenamefont {Azad}, \citenamefont {Bl{\'a}zquez-Salcedo}, \citenamefont {Khoo},\ and\ \citenamefont {Kunz}}]{Azad2024}%
  \BibitemOpen
  \bibfield  {author} {\bibinfo {author} {\bibfnamefont {B.}~\bibnamefont {Azad}}, \bibinfo {author} {\bibfnamefont {J.~L.}\ \bibnamefont {Bl{\'a}zquez-Salcedo}}, \bibinfo {author} {\bibfnamefont {F.~S.}\ \bibnamefont {Khoo}},\ and\ \bibinfo {author} {\bibfnamefont {J.}~\bibnamefont {Kunz}},\ }\href {https://doi.org/10.1016/j.physletb.2023.138349} {\bibfield  {journal} {\bibinfo  {journal} {Phys. Lett. B}\ }\textbf {\bibinfo {volume} {848}},\ \bibinfo {pages} {138349} (\bibinfo {year} {2024})}\BibitemShut {NoStop}%
\bibitem [{\citenamefont {Horvat}\ \emph {et~al.}(2011)\citenamefont {Horvat}, \citenamefont {Ilijić},\ and\ \citenamefont {Marunović}}]{Horvat2011}%
  \BibitemOpen
  \bibfield  {author} {\bibinfo {author} {\bibfnamefont {D.}~\bibnamefont {Horvat}}, \bibinfo {author} {\bibfnamefont {S.}~\bibnamefont {Ilijić}},\ and\ \bibinfo {author} {\bibfnamefont {A.}~\bibnamefont {Marunović}},\ }\href {https://doi.org/10.1088/0264-9381/28/2/025009} {\bibfield  {journal} {\bibinfo  {journal} {Class. Quantum Grav.}\ }\textbf {\bibinfo {volume} {28}},\ \bibinfo {pages} {025009} (\bibinfo {year} {2011})}\BibitemShut {NoStop}%
\bibitem [{\citenamefont {Herrera}\ and\ \citenamefont {Santos}(1997)}]{HerreraSantos1997}%
  \BibitemOpen
  \bibfield  {author} {\bibinfo {author} {\bibfnamefont {L.}~\bibnamefont {Herrera}}\ and\ \bibinfo {author} {\bibfnamefont {N.~O.}\ \bibnamefont {Santos}},\ }\href {https://doi.org/10.1016/s0370-1573(96)00042-7} {\bibfield  {journal} {\bibinfo  {journal} {Phys. Rep.}\ }\textbf {\bibinfo {volume} {286}},\ \bibinfo {pages} {53} (\bibinfo {year} {1997})}\BibitemShut {NoStop}%
\end{thebibliography}%
\end{document}